\documentclass[runningheads]{llncs}

\usepackage[T1]{fontenc}
\usepackage{mathtools,amssymb,booktabs,microtype,placeins}
\usepackage{graphicx,tabularx,array,enumerate}
\usepackage[hidelinks]{hyperref}
\usepackage[capitalise,noabbrev]{cleveref}

\def\PaperAuthor{Sebastian M\"uller}
\def\PaperAuthorRunning{S. M\"uller}
\def\PaperInstitute{Aix-Marseille University}
\newcommand{\PaperArtifactStatement}{Try the \href{https://naitsabesmue.github.io/decentralization-calculator/}{\emph{interactive calculator}} with the example in \cref{ex:missing-holdings} or your own balances. \protect\newline Data and code at \href{https://github.com/NaitsabesMue/decentralization-calculator}{\nolinkurl{github.com/NaitsabesMue/decentralization-calculator}}.}

\DeclareMathOperator{\sort}{sort}
\DeclareMathOperator{\CR}{CR}
\DeclareMathOperator{\NC}{NC}
\DeclareMathOperator{\HHI}{HHI}
\DeclareMathOperator{\supp}{supp}
\DeclareMathOperator{\diam}{diam}
\DeclareMathOperator{\TV}{TV}

\newcommand{\R}{\mathbb{R}}
\newcommand{\N}{\mathbb{N}}
\newcommand{\W}{\mathcal{W}}
\newcommand{\Xset}{\mathcal{X}}
\newcommand{\Iset}{\mathcal{I}}
\newcommand{\Fset}{\mathcal{F}}
\newcommand{\Hpath}{\mathcal{H}}
\newcommand{\Hill}{\operatorname{N}}
\newcommand{\HD}{\operatorname{LevelCap}}
\newcommand{\SD}{\operatorname{TailTrim}}
\newcommand{\Merge}{\mathrm{Merge}}
\newcommand{\Shift}{\mathrm{Shift}}
\newcommand{\IdAttr}{\mathrm{Id}}

\newcommand{\PaperTitle}{How Informative Are Distribution-Based Decentralization Metrics? Certificates under Capping and Attribution Uncertainty}
\toctitle\expandafter{\PaperTitle}
\title{\PaperTitle\thanks{\PaperArtifactStatement}}
\titlerunning{How Informative Are Distribution-Based Decentralization Metrics?}

\author{\PaperAuthor}
\authorrunning{\PaperAuthorRunning}
\institute{\PaperInstitute}

\begin{document}

\maketitle

\begin{abstract}
Blockchain decentralization is often assessed from the distribution of tokens or stake across addresses or validators.
We call these recorded identifiers \emph{labels} and the entities controlling their resources \emph{controllers}.
The records may omit small holdings, different labels may share a controller, and a single label may hold resources for multiple controllers.
Which conclusions about decentralization remain valid despite these uncertainties?
We report a \emph{certificate}: an interval containing all metric values compatible with the observations and natural models on the controllers.
Our bounds combine uncertainty from observing only the largest holdings (\emph{capping}) with uncertainty about their controllers (\emph{attribution}).
\emph{Merge} models labels with a common controller by combining their holdings.
\emph{Shift} also permits partial reassignment; both models bound the fraction of resource reassigned.
We derive sharp intervals and conservative bounds for distribution-based decentralization metrics and illustrate their sensitivity to the assumptions about omitted holdings and controller attribution.
For power-sum metrics, including the Herfindahl--Hirschman index, uncertainty due to capping vanishes as the omitted mass decreases, while Gini and Shannon entropy can retain wide intervals even with a small omitted mass.

We illustrate the framework with Bitcoin and Ethereum data and revisit comparisons based on published blockchain measurements.
These examples show how assumptions about omitted holdings and controller attribution determine which decentralization conclusions the data support.
\end{abstract}

\section{Introduction}

How decentralized is a blockchain?
One way to approach this question is to examine how widely tokens or stake are distributed \cite{srinivasan2017,kusmierz2022,juodis2024,irresberger2023,ovezik2025,motepalli2025}.
On public blockchains, anyone can inspect the ledger. But even if we know the balance of every address or the stake assigned to every validator, how much do we know about who actually controls these holdings?

Consider Bitcoin.
On 23 September 2025, the $10{,}000$ largest balances in a published dataset accounted for $53.91\%$ of the reported circulating supply \cite{rphilippBitcoinTop1M2025,coinmarketcapHistoricalSnapshot20250923}.
Does it follow that $10{,}000$ or fewer owners held more than half of all bitcoin in circulation?

If each balance belongs to a single owner, the answer is yes, even when several balances belong to the same owner.
An exchange, however, may hold bitcoin on behalf of many customers \cite{coinbasePrimeTradingBalance}.
Even a complete list would then leave the ownership question open.

How much uncertainty about ownership can we allow before the answer changes?
The $10{,}000$ largest balances exceed half the supply by $3.91$ percentage points.
Suppose we start by assigning each balance to a different owner.
If we reassign at most $3.9\%$ of the supply, the owners initially assigned the $10{,}000$ largest balances still hold more than half between them.
At $4\%$, \cref{sec:bitcoin-attribution} gives an allocation in which even the $10{,}000$ largest owners together hold only $49.91\%$.

A reliable measure of decentralization should reveal how much its value depends on what we observe and what we assume about control.
We therefore propose reporting each metric together with a \emph{certificate}, an interval containing every value consistent with the observations and the stated assumptions.
For example, if the upper bound for one network lies below the lower bound for another, every permitted allocation gives the same ordering.

\paragraph{Sources of uncertainty.}
The Bitcoin dataset lists the one million largest balances, which together account for $93.14\%$ of the reported circulating supply \cite{rphilippBitcoinTop1M2025,coinmarketcapHistoricalSnapshot20250923}.
The list leaves open how the remaining $6.86\%$ is distributed.
We call the restriction to the largest holdings \emph{capping}.

Even a complete list may leave us unsure which holdings belong together or should be divided among several actors.
An address or validator identifier serves as a \emph{label} for a holding.
We call the actors whose shares we want to measure \emph{controllers}.
Determining how to assign holdings to controllers is the \emph{attribution} problem.

In the exchange example, the exchange controls the keys to the address while its customers own the deposited funds.
To measure ownership, we divide that balance among the customers according to their claims.
Conversely, a single operator may run several validators \cite{lidoValidatorKeys}.
To measure operational control, we add the stake of all validators that operator runs.

We study two models with the same \emph{budget}, a limit on the fraction of the resource that may be reassigned.
\emph{Merge} groups whole holdings under common control.
\emph{Shift} also permits parts of a holding to belong to different controllers.

When decisions depend on a decentralization metric, an owner may have an incentive to spread a balance across several addresses without giving up control \cite{yaish2025}.
Merge accounts for this possibility when the budget covers all but the largest of that owner's balances, together with the cost of any other groupings.

\paragraph{Contributions.}
We build on the theory of partial identification \cite{manski2005,molinari2020} to bound each metric over all ways of completing the list and assigning holdings to controllers.
By varying one assumption at a time, we can ask what a longer list would settle and what we would learn by identifying the owners of the balances already on the list.
The same framework gives bounds when both sources of uncertainty are present.
A \emph{sharp} certificate is the smallest closed interval containing all permitted values.
Where computing its endpoints is difficult, we give \emph{conservative} bounds that may yield a wider interval.

How much a longer list helps depends on the metric.
For the Herfindahl--Hirschman index (HHI) across labels, the interval width is at most the square of the omitted share.
We give corresponding bounds for all power sums of order greater than one.
For the Gini coefficient and Shannon entropy, even an arbitrarily small omitted share can leave substantial uncertainty if the number of missing holdings is unrestricted.
Knowing that number narrows the range of possible values across labels, but a single balance may still belong to many owners.

When the number of missing holdings is unrestricted and their combined share covers the reassignment budget, Merge and Shift give the same maximum HHI.
Their lower bounds can differ because only Shift allows us to divide a large holding among several owners.

We can also ask how much reassignment a comparison can tolerate, even when we have no reliable estimate of attribution errors.
We allow the same fraction of each system's resource to be reassigned.
The \emph{breakdown budget} marks the boundary between a guaranteed strict ordering and a possible tie or reversal.

\paragraph{Empirical findings (\cref{sec:empirical}).}
\begin{itemize}
\item \emph{Bitcoin.}
With $6.86\%$ of the supply missing, the HHI certificate across balance records has width below $0.001\%$ of its lower endpoint.
Combining the two largest reported balances under one owner would raise HHI by about $31\%$ for every possible distribution of the missing balances.

\item \emph{Proof-of-stake systems.}
We revisit the validator weights published by Motepalli and Jacobsen \cite{motepalli2025} for ten networks.
At a hypothetical budget of $5\%$ of each network's stake, 13 of the 45 pairwise HHI orderings can reverse under Merge and 28 under Shift.
We consider each pair separately.

\item \emph{Ethereum.}
Assume each validator has a single controller of its withdrawals. Two validators with recorded withdrawal addresses have the same controller if and only if those addresses match.
Only $0.66\%$ of the observed effective balance then remains unattributed.
Depending on how we group the remaining validators, the minimum number of controllers needed to account for half the stake lies between 61 and 65.
\end{itemize}

\paragraph{Scope.}
Our measures describe how a resource such as stake is distributed among actors such as validators, operators or investors.

\section{Measuring distribution-based decentralization}
\label{sec:measurement}

\subsection{Resources, labels and controllers}
\label{sec:resources}

Suppose the largest validator accounts for $8\%$ of the total stake.
An operator who runs three smaller validators with $4\%$ each is responsible for $12\%$ of the stake.
That same stake may belong to many investors, each of whom owns only a small fraction of it.

Here the \emph{resource} is stake, and each validator identifier serves as a \emph{label}.
For operational control, the \emph{controllers} are the operators, so we attribute the entire $12\%$ to one operator.
For ownership, the controllers are the investors, so we divide the stake according to their claims.
Dividing each holding by the total stake gives its \emph{share}.

\subsection{Decentralization metrics}
\label{sec:metric-primer}

The following metrics apply to any complete distribution of resource shares.
In the example above, we could evaluate each metric across validators, operators or stake owners.

Let $z=(z_1,\dots,z_n)$ denote the positive shares, ordered from largest to smallest, so that $z_1\ge \cdots \ge z_n>0$ and $\sum_i z_i=1$.
When taking sums, we set $z_i=0$ for $i>n$.

\paragraph{Concentration ratios and threshold counts.}
What percentage of the resource do the $k$ largest holders account for?
Conversely, what is the smallest number of holders whose combined share reaches a threshold $\tau$?
For an integer $k\ge1$ and $\tau\in(0,1]$, we define the concentration ratio $\CR_k$ and the threshold count $\NC_\tau$ by
\begin{equation}\label{eq:cr-nc-def}
 \CR_k(z):=\sum_{i=1}^k z_i,
 \qquad \NC_\tau(z):=\min\{k:\CR_k(z)\ge\tau\}.
\end{equation}
In our example, the largest validator accounts for $8\%$ of the stake, whereas the largest operator controls at least $12\%$.
The largest validator and any one of the three $4\%$ validators together reach $12\%$.
The threshold count at $12\%$ is therefore two for validators and one for operators.
The related Nakamoto coefficient is the minimum number of entities needed to compromise a given subsystem~\cite{srinivasan2017}.

\paragraph{Power sums and HHI.}
Power sums measure how strongly the resource is concentrated in large holdings.
For $p=2$, the power sum is the Herfindahl--Hirschman index (HHI) \cite{hirschman1945,herfindahl1950}.
\begin{equation}\label{eq:sp-def}
 S_p(z):=\sum_i z_i^p\quad(p>1),
 \qquad
 \HHI(z):=S_2(z).
\end{equation}
For two shares $s>t>0$, the ratio of their contributions is $(s/t)^p$.
Increasing $p$ therefore gives the larger holding more weight relative to the smaller one.
For fixed $p$, higher values of $S_p$ indicate greater concentration.
In our example, the three validators with $4\%$ each contribute $3\cdot 0.04^2=0.0048$ to HHI.
Combining these three holdings under one operator increases their contribution to $0.12^2=0.0144$.

For $n$ equal holdings, $S_p(z)=n^{1-p}$, so HHI is $1/n$.
When a single holder accounts for the entire resource, $S_p(z)$ reaches its maximum of one for every $p>1$.

\paragraph{Gini coefficient.}
The Gini coefficient measures inequality by comparing every pair of positive holdings \cite{gini1912}.
\begin{equation}\label{eq:gini-entropy-def}
 G(z):=\frac{1}{2n}\sum_{i,j=1}^n|z_i-z_j|.
\end{equation}
The diagonal terms vanish. For $i\ne j$, we have $|z_i-z_j|\le z_i+z_j$.
Each share appears $2(n-1)$ times in the sum of these upper bounds, so $0\le G(z)\le 1-1/n$.
Equal holdings give a Gini coefficient of zero, regardless of their number.
The Gini coefficient therefore cannot distinguish between two equal holdings and a million equal holdings.

\paragraph{Shannon entropy.}
Entropy reflects both the number of positive holdings and how evenly the resource is distributed among them \cite{shannon1948}.
\begin{equation}\label{eq:entropy-def}
 H(z):=-\sum_i z_i\log z_i.
\end{equation}
We use natural logarithms and the convention $0\log0:=0$.
A single holding gives entropy zero.
For a fixed number $n$ of positive holdings, entropy reaches its maximum of $\log n$ when all shares are equal.
Two equal holdings therefore give entropy $\log 2$, and a million equal holdings give $\log(10^6)$.

\Cref{app:other-metrics} introduces Hill numbers, which express concentration as the number of equal holdings that would give the same score.

\section{A framework for measurement uncertainty}
\label{sec:model}

Each metric in \cref{sec:metric-primer} assigns a single value to a complete distribution.
Which values are possible when we know only the largest holdings and have incomplete information about who controls them?
We first consider all ways to complete the list of holdings.
For each completion, we then consider all assignments to controllers allowed by our assumptions.
Evaluating the metric on each resulting distribution gives the set of possible values.

\subsection{Incomplete observations and capping}
\label{sec:observations}

Suppose a list of the largest validators covers $88\%$ of the stake and the last validator on the list accounts for $4\%$.
What can we infer about the missing $12\%$?
Each missing validator accounts for at most $4\%$ of the stake.
Three more validators with $4\%$ each would fit the observation, as would twelve with $1\%$ each.

We call any complete list consistent with the observation a \emph{completion}.
Let $x=(x_1,\dots,x_m)$ record the shares of all $m$ labels with positive holdings, ordered from largest to smallest.
Thus $x$ belongs to
\begin{equation}\label{eq:complete-label-vector}
 \Delta_m^\downarrow:=\{z\in\R_+^m: z_1\ge\cdots\ge z_m>0,\ \textstyle\sum_{i=1}^m z_i=1\}.
\end{equation}
We set $x_i=0$ for $i>m$ when taking sums.
Write $\Xset(O)$ for the set of completions of an observation $O$.
A complete list determines $x$ exactly, so $\Xset(x)=\{x\}$.

A capped list reports the $N$ largest holdings, with $N<m$.
We measure each holding as a share of the \emph{entire} resource, including the part omitted from the list.
The omitted share $T_N$ and the number $M_N$ of missing positive holdings are
\begin{equation}\label{eq:tail-quantities}
 T_N:=1-\sum_{i=1}^N x_i,
 \qquad
 M_N:=m-N.
\end{equation}
The reported shares determine $T_N$.
To know $M_N$, we need additional information, such as a separate count of all validators with positive stake.
We denote the observation without this count by $O_N$ and the one with it by $O_N^+$. Thus
\begin{equation}\label{eq:topn-observations}
 O_N(x):=(x_1,\dots,x_N,T_N),
 \qquad
 O_N^+(x):=(x_1,\dots,x_N,T_N,M_N).
\end{equation}

Write $\Delta_*:=\bigcup_{m\ge1}\Delta_m^\downarrow$ for the set of all finite lists of positive shares in decreasing order.
A completion must agree with the reported holdings and, when known, the number of missing positive holdings.
\begin{equation}\label{eq:topn-completions}
\begin{aligned}
 \Xset(O_N(x))&=\{u\in\Delta_*:u_i=x_i\text{ for }1\le i\le N\},\\
 \Xset(O_N^+(x))&=\Xset(O_N(x))\cap\Delta_{N+M_N}^\downarrow.
\end{aligned}
\end{equation}
Since the shares are ordered and sum to one, every omitted holding is at most $x_N$ and together they account for $T_N$.
A reported count $M_N$ is consistent with the list precisely when $M_N x_N\ge T_N$.

We allow arbitrarily small positive shares.
If every positive balance must contain at least one indivisible unit, the number of missing balances cannot exceed the number of omitted units.
Our bounds still apply, although this additional restriction may narrow the sharp certificate.

Our examples specify the total used to convert balances or stake into shares.
When several totals are plausible, we can repeat the calculation for each and include all resulting completions (\cref{app:denominator}).

\subsection{Attribution uncertainty}\label{sec:attribution-models}

Return to the three validators with $4\%$ each in \cref{sec:resources}.
Several validators may have the same operator, and a single validator's stake may belong to several investors.
How much of the stake would we need to reassign to account for either possibility?

For each completion $x$, we start with a separate \emph{provisional controller} for each label.
For any proposed allocation, we measure the smallest fraction of the total resource that must be reassigned to obtain it.
In both models the \emph{reassignment budget} $\rho\in[0,1]$ limits this fraction.

Let $I=\{1,\ldots,m\}$ index the labels and write $x(B):=\sum_{i\in B}x_i$ for the share held by a group $B\subseteq I$.

\begin{definition}[Merge attribution model]\label{def:merge}
Several labels may share one controller.
Each label contributes its entire holding to that controller's share.
Grouping the labels by controller gives a partition $\Pi$ of $I$.

At most one holding in each group $B$ can stay with its provisional controller.
The minimum share that must be reassigned is therefore the group total minus its largest holding.
Write $C_\Pi(x)$ for the controller shares in decreasing order and $R_x(\Pi)$ for the total share reassigned across all groups.
\begin{equation}\label{eq:merge-coarsening}
 C_\Pi(x):=\bigl(x(B)\bigr)_{B\in\Pi}^{\downarrow},
 \qquad
 R_x(\Pi):=\sum_{B\in\Pi}\left(x(B)-\max_{i\in B}x_i\right).
\end{equation}
The possible distributions under $\Merge(\rho)$ are
\begin{equation}\label{eq:merge-feasible-set}
 \W_{\Merge(\rho)}(x):=\{C_\Pi(x):R_x(\Pi)\le\rho\}.
\end{equation}
\end{definition}

In our example, the three validators together give one operator control over $12\%$ of the stake.
Grouping them requires reassigning only $8\%$, since one $4\%$ holding can stay with its provisional controller.

\begin{definition}[Shift attribution model]\label{def:shift}
Each label's holding may be divided among controllers.
Let $I^+$ be any finite set containing $I$, and assign an initial share of zero to each additional controller in $I^+\setminus I$.
Write $\Delta(I^+)$ for the nonnegative vectors on $I^+$ whose entries sum to one.
For a proposed allocation $w\in\Delta(I^+)$, compare the shares of the same controllers in $x$ and $w$ before sorting.
The \emph{total variation distance} between the two allocations is
\begin{equation}\label{eq:shift-tv}
 d_{\TV}(w,x):=\frac12\sum_{i\in I^+}|w_i-x_i|.
\end{equation}
In the example, one controller gains eight percentage points and two others each lose four.
Summing the absolute changes counts the reassigned stake twice, once as a loss and once as a gain.
Half this sum is the minimum share that must be reassigned to obtain $w$ from $x$.
The possible allocations under $\Shift(\rho)$ are
\begin{equation}\label{eq:shift-feasible-set}
 \W_{\Shift(\rho)}(x):=
 \bigcup_{\substack{I^+\supseteq I\\ I^+\ \mathrm{finite}}}
 \{w\in\Delta(I^+):d_{\TV}(w,x)\le\rho\}.
\end{equation}
\end{definition}

For example, assigning a quarter of one validator's $4\%$ stake to a second owner uses just $1\%$ of the total stake.
That owner might already hold stake elsewhere or might be absent from the list.
When the evidence rules out additional controllers, we can restrict Shift to $I^+=I$. Some initial shares may still fall to zero.
We will see in \cref{sec:validators} that this restriction can change which comparisons hold.

\subsection{Identified sets and certificates}
\label{sec:certificates}

A different completion or a different attribution can change the answer to the same measurement question.
We use $x$ for a complete list of label shares and $w$ for an allocation across controllers.
The vector $z$ in \cref{sec:metric-primer} can represent either distribution once its positive shares are sorted.

\begin{definition}[Identified set and certificate]\label{def:identified-set}
Let $O$ be an observation with at least one completion.
For each $x\in\Xset(O)$, let $\W_\Theta(x)$ contain all allocations $w$ allowed by the attribution model $\Theta$.
We use $\Theta=\Merge(\rho)$ or $\Shift(\rho)$ for measurements across controllers.
To measure the distribution across labels alone, we use the identity $\W_{\IdAttr}(x):=\{x\}$.

For a metric $M$ in \cref{sec:metric-primer}, $M(w)$ denotes its value on the positive shares of $w$ sorted in decreasing order.
Taking all completions and all permitted allocations gives the \emph{identified set}
\begin{equation}\label{eq:identified-set}
 \Iset_M(O;\Theta):=\{M(w): x\in\Xset(O),\ w\in\W_\Theta(x)\}.
\end{equation}
Its lower and upper endpoints are
\begin{equation}\label{eq:certificate-endpoints}
 L_M(O;\Theta):=\inf \Iset_M(O;\Theta),
 \qquad
 U_M(O;\Theta):=\sup \Iset_M(O;\Theta).
\end{equation}
A \emph{certificate} is a closed interval containing every value in this set.
The smallest such interval $[L_M(O;\Theta),U_M(O;\Theta)]$ is \emph{sharp}.
A \emph{conservative} certificate may be wider.
We allow unbounded intervals and write $\diam(A):=\sup A-\inf A$ for the width of a nonempty set $A\subseteq\R$.
\end{definition}

For example, two labels with shares $0.6$ and $0.4$ can remain separate or share a controller under $\Merge(0.4)$.
Their HHI is either $0.52$ or $1$.
The sharp certificate is $[0.52,1]$, even though no grouping gives a value strictly between these endpoints.
An endpoint itself can be a limit, as illustrated in \cref{ex:missing-holdings}.

The guarantee is conditional on the observation and the attribution assumptions.
It neither verifies these assumptions nor assigns probabilities to possible allocations.

What happens to the set of possible values when we restrict each label to one controller?

\begin{lemma}[Merge embeds in Shift]\label{lem:merge-shift-nesting}
Let $x$ be complete and let $\rho\in[0,1]$.
For every metric $M$ defined in \cref{sec:metric-primer},
\begin{equation}\label{eq:merge-shift-nesting}
 \Iset_M(x;\Merge(\rho))\subseteq \Iset_M(x;\Shift(\rho)).
\end{equation}
\end{lemma}
\begin{proof}
Fix a feasible partition $\Pi$.
For each group $B$, choose a label $j_B$ with largest holding and transfer to it the holdings of every other label in $B$.
The resulting allocation $w$ satisfies
\[
 d_{\TV}(w,x)=\sum_{B\in\Pi}\bigl(x(B)-x_{j_B}\bigr)=R_x(\Pi)\le\rho.
\]
Sorting its positive coordinates gives $C_\Pi(x)$, so every Merge metric value is also a Shift metric value.
\end{proof}
Applying the lemma to each completion gives the same inclusion for a capped list.
At a common budget, the sharp Merge certificate therefore lies inside the sharp Shift certificate.

\subsection{What can three reported balances tell us?}
\label{ex:missing-holdings}

Suppose the three largest addresses hold $50\%$, $20\%$ and $15\%$ of a token supply.
How much can the missing $15\%$ change the HHI across addresses?
The three reported balances contribute $0.50^2+0.20^2+0.15^2=0.3125$.
A single address holding the missing $15\%$ would add $0.15^2=0.0225$.
Dividing that share equally among more and more addresses makes its contribution arbitrarily small.
The sharp certificate is $[0.3125,0.3350]$.
No completion attains the lower endpoint, since every missing balance contributes a positive amount.

The same observation leaves much greater uncertainty about the Gini coefficient.
Placing the missing $15\%$ in one address gives Gini $0.275$.
Splitting the missing $15\%$ equally among increasingly many addresses makes Gini approach $0.85$.
To see how Gini can approach one, distribute just $1\%$ of the supply equally among many addresses and leave the other $14\%$ in one address.
As the number of small balances grows, Gini approaches $0.99$.
Repeating this construction with an arbitrarily small fraction in place of $1\%$ brings the limit arbitrarily close to one (\cref{app:wealth-gini}).
The sharp Gini certificate is therefore $[0.275,1]$ (\cref{app:count-sensitive}).
Its width is $0.725$ on a scale from zero to one, even though $85\%$ of the resource is observed and we have not yet introduced uncertainty about control.
Knowing that exactly two addresses hold the missing $15\%$ would narrow the Gini interval to $[0.39,0.42]$, a width of just $0.03$.

Suppose again that we know only the three largest balances.
We now ask about the HHI across owners and allow up to $30\%$ of the supply to be reassigned.
Under Merge, the owner of the $50\%$ balance could also own the third address and all the missing balances.
This uses the entire budget, giving two owners with shares of $80\%$ and $20\%$ and the largest possible HHI, $0.6800$.
The smallest value is still approached by keeping every address under separate control and spreading the omitted resource among increasingly many addresses.
The controller-level HHI certificate under capping and Merge is therefore $[0.3125,0.6800]$.

At the same budget, Shift gives the sharp certificate $[0.1025,0.6800]$ (\cref{thm:composition}).
Here the upper endpoints coincide, but Shift can also reduce HHI by dividing observed holdings among additional controllers.
The lower endpoint is approached by reducing the largest share from $50\%$ to $20\%$ and spreading both the reassigned $30\%$ and the omitted $15\%$ among increasingly many small holdings.

Must one owner hold at least half the supply?
Under Merge, the owner of the largest address does.
Under Shift, that balance could belong to four people holding $20\%$, $10\%$, $10\%$ and $10\%$ of the supply.
If every other balance has a separate owner, the two largest owners hold just $40\%$ between them.
The three largest hold $55\%$, so it takes three owners to reach half.

\section{Using the framework}\label{sec:using}
Suppose we know who operates some validators and have only stake balances for the rest.
How can we use the known assignments without assuming that every remaining validator has a different operator?
We first specify the measurement, then show how the evidence can justify a budget.
When the evidence is insufficient, we can still determine how much uncertainty a comparison tolerates.

\subsection{Choosing the observation and the attribution model}
\label{sec:model-choice}

\paragraph{Specify the quantity being compared.}
For a comparison of operators, the relevant holding might be the total stake of all validators that an operator runs.
For a comparison of investors, the relevant holding might be each investor's claim on that stake.
The same records can inform both questions, but they require different evidence.
In either case, state the date, which holdings qualify, and the total used to compute shares.
For a capped list, report the fraction covered and check that no omitted holding can exceed the last reported one.
For instance, excluding exchange addresses can invalidate the bound on missing balances.

\paragraph{Decide which assignments are possible.}
When each validator has a single operator, Merge allows one operator to run several validators.
When a validator pools funds from many investors, Shift also allows fractions of its stake to be attributed to different investors.
Dividing an economic claim in this way says nothing about whether the investors can operate the validator independently.
Neither model describes a decision that requires several parties to act jointly.

\subsection{From evidence to a reassignment budget}\label{app:attribution-evidence}

\paragraph{Use known assignments first.}
Address clustering, custody records and the rules of a smart contract can provide evidence about control \cite{meiklejohn2013,kappos2022,chemaya2025,nadler2022decentralized}.
Suppose two validators hold $8\%$ and $7\%$ of the stake and we know that the same operator runs both.
Starting from separate validators, a Merge budget of $5\%$ would exclude the known grouping.
We can instead start with the operator's combined $15\%$ and bound only the remaining uncertainty.
Grouping reported validators changes the operator totals, but the original limit on each missing validator's stake still applies.

\paragraph{Bound the share whose attribution remains uncertain.}
After incorporating known assignments, use each established group as one label.
Write $x$ for the resulting provisional shares and $\mathcal U$ for the set of labels whose controllers remain unresolved.
Under Merge, suppose the labels outside $\mathcal U$ are known to have distinct controllers.
Then each possible group contains at most one label outside $\mathcal U$.
We can keep that label in place, or any one label if the entire group is unresolved.
Only holdings in $\mathcal U$ need to move, so
\[
 R_x(\Pi)\le x(\mathcal U).
\]
Retaining the largest label in each group can only decrease this cost.
The budget $\rho=x(\mathcal U)$ is therefore sufficient.
Keeping the known groups separate can give tighter bounds than using the budget alone, as in \cref{sec:ethereum}.

Under Shift, suppose all holdings outside $\mathcal U$ have already been assigned correctly.
Even if the entire share of every unresolved label has to be reassigned, the resulting allocation $w$ satisfies
\begin{equation}\label{eq:evidence-shift-bound}
 d_{\TV}(w,x)\le x(\mathcal U).
\end{equation}
For a capped list, either argument must cover every possible completion.
If all omitted holdings are unresolved, include their total share $T_N$ once in the budget.

\paragraph{When no bound is known.}
When the available evidence gives no reliable upper bound on the share that may need to be reassigned, we vary $\rho$.
For example, a comparison may hold whenever at most $5\%$ of the resource is reassigned.
To apply this guarantee to the actual distribution, we would need evidence for both the attribution model and the $5\%$ limit.

\subsection{How much uncertainty can a comparison tolerate?}
\label{sec:comparison}

Suppose system $A$ has a lower observed HHI than system $B$.
For a given budget, let $[L_A,U_A]$ and $[L_B,U_B]$ be their controller-level certificates.
If $U_A<L_B$, every allowed assignment preserves the ordering.
This conclusion holds even for conservative certificates.

For the converse, suppose any permitted allocation in $A$ can be paired with any permitted allocation in $B$.
If both certificates are sharp, the ordering can reverse exactly when $U_A>L_B$.
Indeed, each system can approach its endpoint as closely as needed.
When $U_A=L_B$, a tie requires both endpoints to be attained.
For conservative certificates, overlap alone is inconclusive.

Following the sensitivity analysis of Masten and Poirier \cite{masten2020breakdown}, we ask how far the budget can increase before a tie or reversal becomes possible.
Consider any metric $M$ for which the reported value in $A$ is below the one in $B$. Let $\Theta_\rho$ denote the chosen attribution model with budget $\rho$ in each system.
Define the \emph{breakdown budget} by
\begin{equation}\label{eq:breakdown}
\begin{aligned}
 \rho^\star_\Theta(A,B)=\inf\{\,\rho\in[0,1]:\ &u\ge v\text{ for some }
 u\in\Iset_M(O_A;\Theta_\rho),\\[-2pt]
 &v\in\Iset_M(O_B;\Theta_\rho)\,\}.
\end{aligned}
\end{equation}
We take $\inf\varnothing=+\infty$.
Every smaller budget preserves the strict comparison.
At every larger admissible budget a tie or reversal is possible, since increasing the budget retains all earlier assignments.
The comparison may still hold at the boundary itself.
\Cref{app:breakdown} explains how we locate this boundary for the validator data.

\section{Certificates under joint uncertainty}\label{sec:composition}

What would we learn by recovering more balances?
In \cref{ex:missing-holdings}, the three largest addresses hold $85\%$ of the supply whether one address holds the missing $15\%$ or a million addresses share it equally.
The missing balances contribute at most $0.15^2$ to HHI.
For Gini and entropy, however, the two ways of dividing the missing share give very different answers.

\Cref{tab:taxonomy} compares the bounds for each metric under capping alone, attribution alone and both together.
\Cref{sec:observation-results,sec:attribution-results} explain the separate effects of capping and attribution, with the full formulas in \cref{sec:capping,sec:static}.
\Cref{app:composition-proofs} gives the proofs of the three joint results (\cref{thm:composition,thm:joint-head,thm:joint-gini-entropy}).

\begin{table}[!t]
\centering
\footnotesize
\caption{What can be inferred about each metric? The number of omitted holdings is unknown unless specified. Shift allows additional controllers. In the last column, $\rho$ is the reassignment budget and $T_N$ is the omitted share.}
\label{tab:taxonomy}
\begingroup
\setlength{\tabcolsep}{3.5pt}
\renewcommand{\arraystretch}{1.05}
\begin{tabularx}{\linewidth}{@{}>{\raggedright\arraybackslash}p{0.14\linewidth}*{3}{>{\raggedright\arraybackslash}X}@{}}
\toprule
Metric & Capping alone & Attribution alone & Joint uncertainty \\
\midrule
$\CR_k$ and $\NC_\tau$ &
Exact if the list includes rank $k$ or reaches $\tau$, respectively (\cref{thm:capped-CR,cor:cappedNC}). &
Merge cannot lower $\CR_k$ or raise $\NC_\tau$. Shift gives sharp bounds in both directions (\cref{thm:merge-head,thm:shift-head}). &
Both Shift bounds are sharp. Under Merge, the lower bound on $\CR_k$ and the upper bound on $\NC_\tau$ are sharp. The other bounds are sharp if $\rho\le T_N$ (\cref{thm:joint-head}). \\
\midrule
$S_p$ with $p>1$, including HHI &
The sharp interval has width at most $T_N^p$ (\cref{thm:Spcap}). &
Merge cannot reduce $S_p$. Shift can lower it by dividing holdings (\cref{thm:merge-power,thm:shift-power}). &
Both Shift bounds and the Merge lower bound are sharp. The Shift upper bound is sharp for Merge if $\rho\le T_N$ and may be loose otherwise (\cref{thm:composition}). \\
\midrule
Gini and entropy &
If $M_N$ is known, the Gini interval has width at most $T_N$ and entropy is at most $\log(N+M_N)$ (\cref{prop:gini-cap,prop:entropy-cap,prop:gini-count}). &
Merge allows finitely many groupings. Under Shift with $\rho>0$, Gini can approach one and entropy is unbounded (\cref{prop:gini-shift,prop:entropy-shift}). &
Gini can approach one and entropy is unbounded. Knowing the count rules out both effects under Merge, but they persist under Shift for $\rho>0$ (\cref{thm:joint-gini-entropy}). \\
\bottomrule
\end{tabularx}
\endgroup
\end{table}

\subsection{What does the list establish on its own?}
\label{sec:observation-results}

Suppose we know the $N$ largest holdings and the omitted share, with no bound on the number of missing holdings.
Let $h=(x_1,\ldots,x_N)$ contain the reported shares and let $P_N=1-T_N$ be their sum.
We keep the original total when evaluating sums on $h$.

\paragraph{How many of the largest holdings matter?}
The first $k$ entries determine $\CR_k$ whenever $k\le N$.
For $k>N$, each of the next $k-N$ holdings contributes at most $x_N$.
Together they cannot exceed the omitted share, so the sharp certificate is
\[
 [P_N,\ P_N+\min\{T_N,(k-N)x_N\}].
\]
The lower endpoint follows by dividing the omitted share among increasingly many equal holdings.
Similarly, the list determines $\NC_\tau$ as soon as the reported shares reach $\tau$.
If they fall short, the number needed to make up the difference can be arbitrarily large unless we have further information about the missing holdings.

\paragraph{How much can the missing holdings contribute to HHI?}
Each missing share $y$ satisfies $y^2\le x_N y$.
Adding these inequalities shows that all missing holdings together contribute at most $x_N T_N$.
This can be much smaller than the bound $T_N^2$ obtained by treating the entire omitted share as one holding.

For any $p>1$, convexity gives the largest possible contribution to $S_p$ by making as many missing holdings as possible equal to $x_N$.
Write $T_N=Q_N x_N+R_N$, with $Q_N$ an integer and $0\le R_N<x_N$.
The remaining share $R_N$, if positive, goes to one more label.
At the other extreme, dividing $T_N$ into $\ell$ equal holdings contributes $T_N^p \ell^{1-p}$, which tends to zero as $\ell$ grows.
Thus the sharp certificate has width
\[
 Q_N x_N^p+R_N^p \ \le\ \min\{T_N^p,\,T_N x_N^{p-1}\}.
\]
For HHI this recovers the bounds of Naldi and Flamini \cite{naldi2014interval,naldi2017censoring}.

\paragraph{What does a count add?}
Every reported holding is at least as large as every missing one.
Once we know the number $M_N$ of missing holdings, the sum of all differences between the two groups is fixed at $M_N P_N-NT_N$.
Only the differences among missing holdings can still change.
The sharp Gini interval then has width at most $T_N$ (\cref{prop:gini-count}).

For entropy, dividing $T_N$ among $\ell$ equal holdings contributes $T_N\log(\ell/T_N)$.
For every fixed $T_N>0$, this contribution grows without bound as $\ell$ increases.
Knowing $M_N$ bounds the contribution by $T_N\log(M_N/T_N)$, since equal shares maximize entropy for that count.

\subsection{What remains uncertain when every holding is known?}
\label{sec:attribution-results}

Consider the two holdings $0.6$ and $0.4$ from \cref{sec:certificates}, now with a budget of $0.1$.
Under Merge they must remain separate, so HHI is exactly $0.52$.
Shift can move $0.1$ to the larger holding, giving HHI $0.7^2+0.3^2=0.58$.

For any complete list, merging two holdings of sizes $s$ and $t$ increases HHI by $(s+t)^2-s^2-t^2=2st$.
It follows that the smallest HHI under Merge is the observed value.
To maximize HHI, it suffices to choose which whole holdings to combine with a largest holding (\cref{thm:merge-power}).
The choice of holdings matters as well as their combined share.
Take shares $(0.49,0.26,0.125,0.125)$ and a budget of $0.26$.
Combining the two largest holdings increases HHI by $0.2548$.
Combining the two smallest with the largest increases it by $0.27625$ while reassigning only $25\%$ of the total resource.
The largest holding gains slightly less in the second case, but the contribution lost from the other holdings is only $2(0.125)^2$ instead of $0.26^2$.

Under Shift we can transfer the smallest holdings first and take just the fraction needed from the last one.
Writing $a=\min\{\rho,1-x_1\}$, the largest holding can grow by at most $a$.
The corresponding increase in its square, $2ax_1+a^2$, bounds the increase in total HHI under either model.
The exact maximum under Shift also accounts for what the other holdings lose.
We next show how to do this when some of those holdings are missing.

\subsection{Which holdings supply the reassigned share?}
\label{sec:residuals}

To lower HHI under Shift, we reduce the largest shares to a common level and divide the removed amount among many new controllers.
To raise HHI, we transfer from the smallest holdings to the largest.
The choice of which holdings to reduce also appears in bounds for distributions of fixed length \cite{horodecki2018approximate,hanson2018entropy}.

For example, consider the completion $(0.50,0.20,0.15,0.15)$ of the three reported balances.
Removing $0.30$ from the top leaves $(0.20,0.20,0.15,0.15)$.
Removing it from the bottom leaves $(0.50,0.20,0,0)$.
We call the shares left before redistribution the \emph{residual}.

\begin{definition}[LevelCap and TailTrim residuals]\label{def:residual-operators}
For sorted $x$ and $0\le a\le\sum_i x_i$, let $\HD(x,a)$ be the residual obtained by removing mass $a$ from the largest coordinates until all coordinates above a common cap have been reduced to that cap.
Writing $(t)_+:=\max\{t,0\}$, there is a level $L$ such that
\begin{equation}\label{eq:levelcap-def}
\HD(x,a)_i \;=\; \min\{x_i, L\},
\qquad
\sum_i (x_i - L)_+ \;=\; a.
\end{equation}
For a sorted vector $y$ and $0\le a\le\sum_i y_i$, let $\SD(y,a)$ be the residual obtained by removing mass $a$ from the smallest coordinates first.
We write $\SD((),0)=()$ for the empty list.
\end{definition}

For a residual $v$ we still use the original total when computing $\CR_k$, $S_p$ and $\NC_\tau$.
If $\sum_i v_i<\tau$, we set $\NC_\tau(v)=+\infty$.

\subsection{Power sums and HHI under joint uncertainty}
\label{sec:joint-power}

With a capped list the missing holdings play two roles.
They contribute to the sum of powers, and some may belong to a controller who already has a large reported holding.
Can whole holdings alone achieve the maximum that Shift permits?
We show that this is possible whenever the budget does not exceed the omitted share and the omitted count is unknown.

\begin{theorem}[Power sums]\label{thm:composition}
Let $O:=O_N(x)=(x_1,\dots,x_N,T_N)$ be a top-$N$ observation with an unknown number of omitted holdings.
Write $T_N=Q_Nx_N+R_N$, where $Q_N=\lfloor T_N/x_N\rfloor$ and $0\le R_N<x_N$.
Let $h:=(x_1,\ldots,x_N)$ and $P_N:=\sum_{i=1}^N x_i$.
Fix $p>1$ and a common reassignment bound $\rho\in[0,1]$, and put $a:=\min\{\rho,1-x_1\}$.
Let $z^\star$ append $Q_N$ copies of $x_N$ and, if positive, $R_N$ to $h$; let $y^\star$ be $z^\star$ with its first coordinate removed.
Merge satisfies
\begin{equation}\label{eq:composition-merge-sp}
\begin{aligned}
L_{S_p}\bigl(O;\Merge(\rho)\bigr)&=S_p(h),\\
U_{S_p}\bigl(O;\Merge(\rho)\bigr)&\le U_{S_p}\bigl(O;\Shift(\rho)\bigr).
\end{aligned}
\end{equation}
The sharp Shift endpoints are
\begin{align}
L_{S_p}\bigl(O;\Shift(\rho)\bigr)
&=S_p\bigl(\HD(h,\min\{\rho,P_N\})\bigr),\label{eq:composition-shift-sp-lower}\\
U_{S_p}\bigl(O;\Shift(\rho)\bigr)
&=(x_1+a)^p+S_p\bigl(\SD(y^\star,a)\bigr)\label{eq:composition-shift-sp-exact}\\
&\le S_p(h)+Q_Nx_N^p+R_N^p+(x_1+a)^p-x_1^p.\label{eq:composition-shift-sp}
\end{align}
The last line is a simpler conservative upper bound for both models.
For HHI, $p=2$, its attribution term is $2ax_1+a^2$.
If $\rho\le T_N$, Merge attains the Shift upper endpoint in \cref{eq:composition-shift-sp-exact}; its power-sum certificate is then sharp at both ends.
\end{theorem}

\paragraph{Why the lower endpoints differ.}
Merge can only increase the sum of powers.
Leaving every label separate and dividing the missing share among more and more labels brings $S_p$ arbitrarily close to $S_p(h)$.
Shift can also reduce the contribution of the reported holdings.
To reduce the sum of powers as far as possible, we use $\HD$ to bring the largest shares down to a common level.
Distributing the removed share among increasingly many additional controllers makes its contribution arbitrarily small.

\paragraph{When can Merge and Shift give the same maximum HHI?}
Under Shift we first make the missing holdings as large as the list permits.
We then transfer from the smallest holdings to the largest.
The result maximizes the combined share of the $k$ largest controllers for every $k$.
A distribution with this property \emph{majorizes} every other feasible distribution.
Since $t\mapsto t^p$ is convex for $p>1$, this also maximizes $S_p$ \cite[Chs.~1,3]{marshall2011majorization}.

When $\rho\le T_N$, the missing holdings can supply the entire amount reassigned.
How can Merge give the same result if Shift takes only part of a missing balance?
Since the number of missing holdings is unknown, the same observation permits two missing balances in its place.
One equals the part transferred and the other equals the remainder.
Each satisfies the original limit $x_N$.
Merge can now assign the first balance in full to the largest holder, together with any missing balances that Shift transferred in full.
Both models give the same distribution across controllers and hence the same maximum for every power sum.

Once $\rho>T_N$, the missing holdings alone cannot supply the entire budget.
The maximum under Shift may then require part of a reported holding.
The upper bound can still be sharp for Merge, as the $30\%$ example in \cref{ex:missing-holdings} shows, but we need a feasible grouping to establish this.

\subsection{Concentration ratios and threshold counts}
\label{sec:joint-thresholds}

The same constructions answer a different question.
Suppose the reported balances include enough holdings to reach half the resource.
After allowing for uncertainty about control, is there still a finite bound on the number of controllers needed to reach half?
The decisive quantity under Shift is the share that must remain with the controllers of the reported holdings.

\begin{theorem}[Concentration ratios and thresholds]\label{thm:joint-head}
Let $O:=O_N(x)$ have omitted mass $T_N>0$ and no known omitted count.
Write $h:=(x_1,\ldots,x_N)$ and $P_N:=\sum_{i=1}^N x_i$.
Fix $\rho\in[0,1]$, an integer $k\ge1$, and $\tau\in(0,1]$, and put $a:=\min\{\rho,P_N\}$.
Under Merge, the capping lower endpoint for $\CR_k$ and upper endpoint for $\NC_\tau$ remain sharp:
\[
L_{\CR_k}(O;\Merge(\rho))=L_{\CR_k}(O;\IdAttr),\qquad
U_{\NC_\tau}(O;\Merge(\rho))=U_{\NC_\tau}(O;\IdAttr).
\]
Under Shift, the sharp concentration-ratio endpoints are
\[
\begin{aligned}
L_{\CR_k}(O;\Shift(\rho))
&=\CR_k\bigl(\HD(h,a)\bigr),\\
U_{\CR_k}(O;\Shift(\rho))
&=\min\{1,U_{\CR_k}(O;\IdAttr)+\rho\}.
\end{aligned}
\]
The sharp threshold-count endpoints under Shift are
\[
\begin{aligned}
L_{\NC_\tau}(O;\Shift(\rho))
&=\min\{j\ge1:U_{\CR_j}(O;\IdAttr)+\rho\ge\tau\},\\
U_{\NC_\tau}(O;\Shift(\rho))
&=\begin{cases}
\NC_\tau\bigl(\HD(h,a)\bigr),&\tau\le P_N-a,\\
+\infty,&\tau>P_N-a.
\end{cases}
\end{aligned}
\]
The Shift upper endpoint for $\CR_k$ and lower endpoint for $\NC_\tau$ are conservative bounds for Merge, and are sharp when $\rho\le T_N$.
\end{theorem}

Suppose the reported holdings account for $55\%$ of the resource, five percentage points more than half.
With a $5\%$ Shift budget, their original controllers still hold at least half between them.
Even a slightly larger budget allows their combined share to fall below half.
By dividing both the omitted and the reassigned shares among sufficiently many additional controllers, we can then make the number needed to reach half arbitrarily large.
Under Merge, the $N$ reported holdings always belong to at most $N$ controllers, so these controllers alone account for at least half.

\subsection{Gini and entropy}
\label{sec:joint-inequality}

A count of the missing labels can substantially narrow a Gini certificate, as in \cref{ex:missing-holdings}.
Does it also limit how many \emph{controllers} enter the calculation?
Under Merge, every controller must account for at least one label.
Under Shift, even one holding can be shared by arbitrarily many controllers.

\begin{theorem}[Gini and entropy]\label{thm:joint-gini-entropy}
Let $O:=O_N(x)$ have omitted mass $T_N>0$ and no known omitted count, and let $\rho\in[0,1]$.
Under either attribution model,
\[
\begin{aligned}
U_G(O;\Merge(\rho))&=U_G(O;\Shift(\rho))=1,\\
U_H(O;\Merge(\rho))&=U_H(O;\Shift(\rho))=+\infty.
\end{aligned}
\]
Under Shift, entropy attains its minimum $L_H(O;\Shift(\rho))=H(v^\star)$ at $v^\star=(x_1+a,\SD(y^\star,a))$, using the notation of \cref{thm:composition}.
It is also the Merge lower endpoint when $\rho\le T_N$.
If the omitted positive count $M_N$ is known, put $O^+:=O_N^+(x)$ and $n:=N+M_N$.
Then Merge has at most $n$ controllers, so
$U_G(O^+;\Merge(\rho))\le1-1/n$ and $U_H(O^+;\Merge(\rho))\le\log n$.
For every $\rho>0$, Shift still has
\[
U_G(O^+;\Shift(\rho))=1,\qquad U_H(O^+;\Shift(\rho))=+\infty.
\]
\end{theorem}

For Gini, we can keep almost all the resource in a fixed number of holdings and divide a vanishing share among increasingly many others.
The proportion of holders who share this vanishing amount tends to one, and so does the Gini coefficient.
For entropy, we divide a \emph{fixed} positive share among increasingly many holders.
An unrestricted number of missing labels allows both constructions even without reassignment.
With a known number of labels, Shift still allows both constructions whenever $\rho>0$, since it permits additional controllers.

The distribution that maximizes HHI also minimizes entropy.
\Cref{app:other-metrics} explains how to express concentration as the number of equal holdings that would give the same score.
\Cref{cor:joint-hill-lower} gives the smallest such effective number of controllers.

\section{Empirical comparisons}
\label{sec:empirical}

For Bitcoin we ask whether the $10{,}000$ largest owners must hold a majority of the supply, and how much we could learn by identifying the owners of the two largest balances.
We then compare ten proof-of-stake networks to see which rankings can reverse when we allow the same fraction of each network's stake to be reassigned.
Finally, we ask how much Ethereum withdrawal addresses tell us about the distribution of stake across the actors who control withdrawals.

\subsection{Bitcoin balances and ownership}
\label{sec:bitcoin-attribution}

The million largest Bitcoin balance records reported for 23 September 2025 cover $93.136\%$ of the stated circulating supply of $19{,}925{,}284$ BTC \cite{rphilippBitcoinTop1M2025,coinmarketcapHistoricalSnapshot20250923}.
We treat each record as one label and assume that the list contains the largest balances and that the reported supply applies to this snapshot.
The release gives no block identifier with which to check the match.
We know neither the number of missing balances nor how the remaining $6.864\%$ is distributed.

\paragraph{Must the 10,000 largest owners hold more than half the supply?}
The $7{,}396$ largest records already account for half the stated supply.
We use $10{,}000$ to give the group a margin above half.
The $10{,}000$ largest records account for $53.9123\%$ of the supply, whatever the missing balances are.
If each record belongs to one owner, at most $10{,}000$ owners therefore hold a majority.

Now suppose some balances may be shared.
Under Shift we start with one provisional owner per record.
The group initially assigned the $10{,}000$ largest balances can lose at most $\rho$ of the supply.
If another owner enters the top $10{,}000$, that owner holds at least as much as the person who drops out.
At a budget of $3.9\%$, the $10{,}000$ largest owners therefore hold at least $53.9123\%-3.9\%=50.0123\%$ of the supply.

For these records we can also attain the bound.
Up to $4\%$ of the supply can be taken from the six largest balances without reducing any of them below the balance at rank $10{,}000$.
Divide that amount equally among the owners of the $10{,}000$ smallest \emph{listed} balances.
Each recipient stays below the balance at rank $10{,}000$, as does every omitted balance.
The share of the $10{,}000$ largest owners therefore falls by exactly the amount reassigned.
At $4\%$ it falls to $49.9123\%$.
The boundary for a strict majority is $\CR_{10^4}(h)-1/2\approx 0.039123$, where $h$ lists the reported shares.
This construction uses only the provisional owners of listed balances.

\begin{figure}[!t]
\centering
\includegraphics[width=\linewidth]{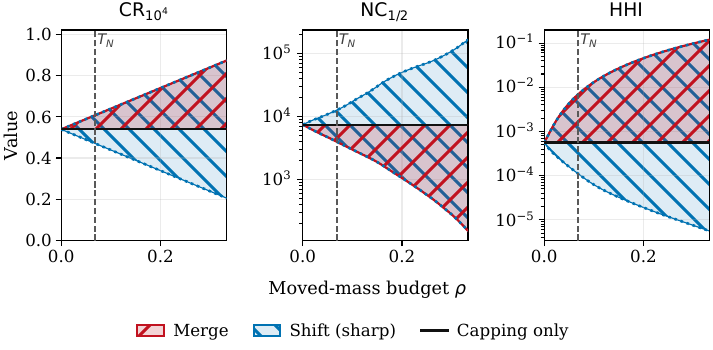}
\caption{Bitcoin certificates as the reassignment budget increases. The million listed records cover $93.136\%$ of the stated supply. The black marks show capping alone. Its HHI interval is too narrow to distinguish from a line at this scale. Red denotes Merge and blue with dotted boundaries denotes Shift. The vertical line marks the omitted share $T_N$. The Merge bounds are sharp up to this line and conservative beyond it. The Shift bounds are sharp throughout.}
\label{fig:attribution-merge-shift}
\end{figure}

\paragraph{Would collecting the missing balances improve the HHI estimate?}
The list omits more than a million bitcoin, but each missing balance is at most $0.9998$ BTC.
The HHI certificate across records has width below $0.001\%$ of its lower endpoint.

Suppose the two largest balances belong to one owner and every other balance has a separate owner.
Combining just these two balances raises HHI by about $31\%$, regardless of how the missing balances are distributed.
For HHI, learning whether those balances belong together could matter more than recovering every missing balance.

\begin{table}[htbp]
\centering
\small
\caption{Bitcoin HHI certificates with $93.136\%$ coverage. Each interval allows all completions of the missing $6.864\%$. Merge uses a conservative upper bound and Shift gives sharp endpoints. We round outwards to five significant digits.}
\label{tab:empirical-certificates}
\setlength{\tabcolsep}{3pt}
\begin{tabularx}{\linewidth}{@{}r>{\centering\arraybackslash}X>{\centering\arraybackslash}X@{}}
\toprule
$\rho$ & Capping and Merge & Capping and Shift \\
\midrule
$0.10$ & $[5.6485\cdot10^{-4},\,1.3061\cdot10^{-2}]$ & $[6.2464\cdot10^{-5},\,1.3061\cdot10^{-2}]$ \\
$0.30$ & $[5.6485\cdot10^{-4},\,9.8051\cdot10^{-2}]$ & $[7.5006\cdot10^{-6},\,9.8051\cdot10^{-2}]$ \\
\bottomrule
\end{tabularx}
\end{table}

\Cref{fig:attribution-merge-shift} shows how the Merge and Shift certificates change as we allow more of the supply to be reassigned.
The black marks show the fixed bounds from capping alone.
\Cref{tab:empirical-certificates} gives the HHI certificates at two budgets above the omitted share, where the general Merge upper bound may be loose.
At $\rho=0.30$, one feasible grouping gives an HHI of $0.098049$, over 170 times the HHI across records.
The models differ most at the lower end.
Merge cannot lower the HHI across records, whereas Shift can bring it down to about one seventy-fifth of that value by dividing balances among more owners.
Both budgets are hypothetical. Estimating how much reassignment is needed would require evidence about ownership.
\Cref{sec:bitcoin-capping,app:bitcoin-joint} give the calculations.

\paragraph{Does the choice of metric change a comparison?}
Juodis et al.\ compare the $10{,}000$ largest addresses in each of Bitcoin and Ethereum, covering about $56\%$ and over $83\%$ of their respective supplies \cite{juodis2024}.
Their Ethereum list has the higher Gini coefficient and HHI.
If we allow each list to be completed separately and place no limit on the number of missing addresses, either network can have the higher Gini across all positive addresses.
For HHI, Bitcoin remains below Ethereum even if we also allow up to $15\%$ of each supply to be reassigned under Merge.
\Cref{app:wealth-gini,app:wealth-hhi} derive these conclusions from the published summaries.
\FloatBarrier

\subsection{How robust are comparisons of validator stake?}\label{sec:validators}

Motepalli and Jacobsen compare ten proof-of-stake systems using validator weights \cite[Table~III]{motepalli2025}.
We take the validators in each of their ten files as the population for that system, dividing every positive weight by the sum in its file.
The files carry different dates. We compare the released weights without assuming that they cover all active validators at a common date.
Using the unrounded weights gives ten distinct HHI values and hence 45 strict pairwise comparisons.

How many of these orderings could reverse if some validators shared an operator?
How many more could reverse if we asked about ownership and several investors could share one validator's stake?
We start from one provisional controller per validator and consider three cases.
Merge keeps each validator's stake intact.
With Shift we first allow partial reassignment among those controllers.
Unrestricted Shift also allows a share to belong to someone absent from the initial allocation.

\begin{table}[htbp]
\centering
\small
\caption{Number of the 45 validator HHI orderings for which a strict reversal is possible. Each pair is considered separately. The budget applies to each system's own stake. The columns count nested sets of pairs and should not be added.}
\label{tab:validator-reversals}
\begin{tabular}{@{}rccc@{}}
\toprule
Budget & Merge & \shortstack{Shift among existing\\controllers} & \shortstack{Shift allowing\\additional controllers} \\
\midrule
$5\%$  & 13 & 26 & 28 \\
$10\%$ & 34 & 42 & 42 \\
$15\%$ & 43 & 45 & 45 \\
\bottomrule
\end{tabular}
\end{table}

\paragraph{How much depends on allowing new controllers?}
At a budget of $5\%$ per system, 13 of the 45 HHI orderings can reverse under Merge (\cref{tab:validator-reversals}).
Allowing partial reassignment among the original controllers raises the count to 26.
Only two further pairs require additional controllers, Aptos--Axelar and Cosmos--Polygon.

For example, grouping several smaller Sui validators with the largest Sui validator raises HHI from $0.01351$ to $0.01894$, above Celo's $0.01881$.
This grouping uses just under $5\%$ of Sui's stake and leaves Celo unchanged.

For Aptos and Axelar, even the largest possible Aptos HHI remains below the smallest Axelar HHI attainable among the original controllers.
Allowing additional controllers lets us divide the reassigned Axelar stake more widely, lowering its HHI enough to reverse the order.
\Cref{app:validator-stake} gives an assignment for each reversal and establishes that every remaining pair retains its original order.

\paragraph{How much reassignment can a comparison tolerate?}
Under unrestricted Shift, the median HHI breakdown budget is $4.38\%$ of each system's stake.
Across the 45 pairs, these budgets range from $0.28\%$ to $12.07\%$.
Each budget tells us how much reassignment a ranking can tolerate. Estimating how much reassignment is needed in practice would require evidence about who controls the validators.

\paragraph{Can the HHI ranking reverse while the threshold rankings hold?}
Aptos and Polygon have the largest HHI breakdown budget under Shift.
At $15\%$, an allocation among their original controllers reverses the HHI ordering.
Under Merge, however, the Aptos HHI is at most $0.04212$, still below Polygon's observed $0.05074$.
Our conservative bound guarantees this ordering through $17.28\%$.
The exact Merge breakdown budget could be larger.

At the same $15\%$ budget, both threshold comparisons hold for every Shift allocation.
Reaching one third of the stake requires at least 10 controllers in Aptos and at most 7 in Polygon.
For two thirds, the corresponding counts are at least 38 and at most 18.
Across all initially strict comparisons the median Shift breakdown budgets are $6.29\%$ for one third and $7.60\%$ for two thirds.
\Cref{app:validator-stake,app:breakdown} give the pairwise tests and the calculation of the breakdown budgets.

\subsection{What do Ethereum withdrawal addresses tell us?}\label{sec:ethereum}

The stake weights alone do not tell us which validators belong together.
On Ethereum, a validator's withdrawal credentials can specify the address that receives its withdrawn ETH \cite{ethcapellawithdrawals,eip7251}.
How much would we learn if that address identified who controls the withdrawn funds?

The September 2026 response from PublicNode's Beacon API contains $901{,}915$ active validator records \cite{ethbeaconapi}.
We weight each validator by its \emph{effective balance}, the stake used to determine its weight in consensus \cite{ethconsensusspecs,ethereumRewardsPenalties}.
All shares refer to the $43{,}367{,}095$ ETH of effective balance in that response.
\Cref{app:additional-empirical} describes the data and the limits of our verification.

\begin{figure}[tp]
\centering
\includegraphics[width=0.90\linewidth]{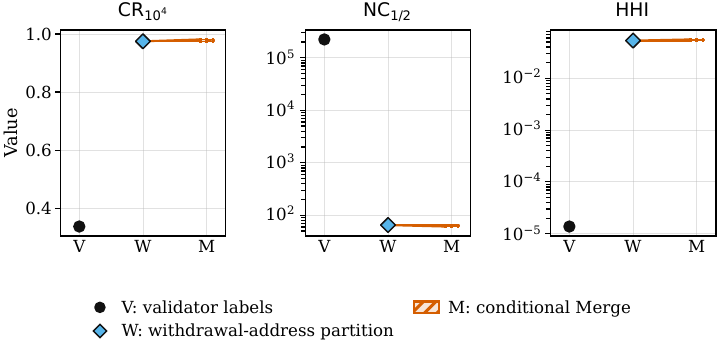}
\caption{Ethereum effective balances at slot $15{,}271{,}392$. V counts each validator separately. W groups validators by withdrawal address and keeps those without one separate. M shows the sharp Merge certificate when only the $0.6575\%$ without an address remains unresolved.}
\label{fig:eth-merge-shift-calibration}
\end{figure}

\paragraph{What we observe.}
Across validator records, it takes $224{,}285$ validators to account for half the effective balance.
Grouping validators that name the same withdrawal address gives $35{,}245$ distinct destinations.
Another $8{,}918$ validators have no such address.
Keeping each of these separate gives $44{,}163$ groups, of which just 65 account for half the balance (\cref{fig:eth-merge-shift-calibration}).

\paragraph{What we assume.}
We assume that each validator has one controller of its withdrawals and that validators with recorded addresses share a controller exactly when their addresses coincide.
A withdrawal address may serve several beneficiaries, and one entity may use several addresses.
Moreover, validators run by different operators can send withdrawals to the same address \cite{ethcapellawithdrawals,lidoWithdrawalVault,lidoValidatorKeys}.
Our calculation therefore concerns control of withdrawals. Counting independent operators would require evidence about who runs each validator.

\paragraph{What follows.}
Only the $8{,}918$ validators without a recorded address remain unresolved.
Together they account for $285{,}126$ ETH, or $0.6575\%$ of the effective balance.
Their whole holdings may join any fixed group or be grouped with one another.
Groups with different recorded addresses must remain separate.

\begin{table}[htbp]
\centering
\footnotesize
\caption{Ethereum metrics across validators (V) and withdrawal groups (W). Conditional Merge varies only the assignment of the $0.6575\%$ of stake with no recorded withdrawal address. Shift starts from W and allows up to $10\%$ of all stake to be reassigned, including stake in the recorded groups. Intervals are rounded outwards.}
\label{tab:eth-merge-shift-summary}
\setlength{\tabcolsep}{3pt}
\begin{tabular*}{\linewidth}{@{\extracolsep{\fill}}lcccc@{}}
\toprule
Metric & \shortstack{Validator\\labels (V)} & \shortstack{Withdrawal\\groups (W)} & \shortstack{Conditional Merge\\certificate} & \shortstack{Shift certificate\\$\rho=0.10$} \\
\midrule
$\CR_{10^4}$ & $0.3367$ & $0.9748$ & $[0.9747,\,0.9814]$ & $[0.8747,\,1]$ \\
$\NC_{1/2}$ & $224{,}285$ & $65$ & $[61,\,65]$ & $[19,\,180]$ \\
$\HHI$ & $1.38\cdot10^{-5}$ & $0.053245$ & $[0.053245,\,0.056102]$ & $[0.02045,\,0.10604]$ \\
\bottomrule
\end{tabular*}
\end{table}

Leaving the unresolved validators separate gives the largest possible count, 65.
Combining holdings can only reduce the number needed to reach half or leave it unchanged.
Even the 60 largest recorded groups together with all unresolved stake account for only $49.992\%$ of the total.
Assigning all unresolved stake to the largest group brings the share of the 61 largest groups to $50.136\%$.
The smallest possible count is therefore 61, and both endpoints of the certificate $[61,65]$ are attained.
The same two groupings give the HHI endpoints in \cref{tab:eth-merge-shift-summary}.

How much do we learn from knowing which validators belong together?
Starting from individual validators, forming the withdrawal groups requires reassigning $90.89\%$ of the effective balance.
If we knew only this budget, our upper bound on HHI under Merge would be about $0.8261$.
Keeping the recorded groups distinct and assigning only validators with no recorded address lowers the upper bound to about $0.0561$ (\cref{app:eth-withdrawal}).
\FloatBarrier

\section{Which additional information would help?}
\label{sec:discussion}

\paragraph{More balances or better attribution?}
For HHI the contribution of the omitted holdings is at most $T_N^2$.
There is no comparable reason for the uncertainty about ownership to disappear as the list grows.
Over all complete lists $x$, the width of the sharp Merge certificate satisfies the tight bound (\cref{thm:optimal-Sp})
\[
 \sup_{x\in\Delta_*}\diam\,\Iset_{\HHI}(x;\Merge(\rho))
 =1-(1-\rho)^2=2\rho-\rho^2.
\]
For $0<\rho<1$, put a share $1-\rho$ in one holding and divide $\rho$ equally among many small holdings.
Once each of these is smaller than $1-\rho$, we can merge all of them into the largest holding.
The initial HHI approaches $(1-\rho)^2$ and the final HHI is one.
Thus even a small reassignment budget can matter when the omitted share is negligible.
For a particular list we can often use the sizes of the largest holdings to obtain a tighter bound, as in the Bitcoin example.

The budget also determines which attempts to influence a score the certificate covers.
Suppose one owner spreads a balance over several addresses.
Under Merge we must allow for all but the largest of that owner's balances, together with the cost of any other groupings.
A smaller budget would exclude this ownership pattern.

\paragraph{How many holdings are missing?}
A count of positive balances can narrow the Gini certificate even when we learn no individual balance.
To bound the Gini coefficient across owners, we must also ask how many owners each balance can represent.
For example, the number of exchange addresses alone places no upper bound on the number of customers with claims on the funds.

\paragraph{Which assumptions could change the conclusion?}
To rule out the Sui--Celo reversal in \cref{sec:validators}, we could investigate whether one operator runs the Sui validators in that example.
Even if the evidence excludes this grouping, we must check whether another grouping can reverse the order.
For Aptos--Axelar, ruling out additional controllers already suffices to preserve the ordering at the same $5\%$ budget.

\paragraph{Can the two assignments be chosen independently?}
Two snapshots may include the same custodians, or two voting rules may apply to the same validators.
Allowing independent assignments gives valid bounds, but a reversal could require inconsistent assumptions about the same entity.
\Cref{app:temporal} shows how to combine certificates for summaries such as the mean over several dates when the assignments at one date place no restrictions on those at another.

\section{Related work}
\label{sec:related}

\paragraph{Measuring blockchain decentralization.}
Surveys distinguish the different resources and layers of a blockchain that may be more or less decentralized \cite{sai2021taxonomy,zhang2022sok,ovezik2025stratified}.
Even after choosing a resource, an analyst must decide which actors to count and how to assign holdings to them.
Ovezik et al.\ show how the observation period and the threshold for including a holding affect the resulting scores \cite{ovezik2025}.
These choices also matter when tracking decentralization over time \cite{ju2025}.
Once the resource and the actors of interest are specified, we ask which conclusions hold across all assignments consistent with the available information.

This question arises both for measurements of mining power and stake \cite{gencer2018,lin2021,irresberger2023,motepalli2025} and for studies of wealth across addresses \cite{kusmierz2022,sai2021characterizing,juodis2024}.
Sai et al.\ show how grouping addresses changes Bitcoin's wealth Gini \cite{sai2021characterizing}.
For Ethereum, Grandjean et al.\ obtain different HHI values for the same stake depending on whether they group validators by operator or by staking pool \cite{grandjean2024ethereum}.

In concurrent work, Liu, Ji and Lin report that grouping addresses by operator more than quadruples the HHI of Chainlink balances \cite[Sec.~5.2.3]{liu2026sameledger}.
They recommend reporting the range across the measurement choices examined.
Our certificate covers every completion and assignment consistent with the observed holdings and the stated attribution assumptions.
Varying the budget then lets us ask how much stake would have to be reassigned to reverse a ranking (\cref{sec:validators}).

\paragraph{Evidence about control.}
Bitcoin transactions can reveal which addresses share a controller \cite{meiklejohn2013,kappos2022,moser2022resurrecting}.
Tracing claims through smart contracts can help attribute token holdings to their owners \cite{nadler2022decentralized}.
Such evidence can fix some assignments while leaving others unresolved.
In our Ethereum example, the assumed link between withdrawal addresses and control narrows the certificate even though we do not know who controls the remaining validators.

When rewards depend on the number of accounts, an actor may benefit from using several identities \cite{halaburda2025platform}.
Yaish et al.\ show that if splitting a holding among identities never changes an inequality measure, its value depends only on total wealth \cite[Cor.~3]{yaish2025}.
All distributions of shares would then have the same score.
We ask how much the score can change when at most a fraction $\rho$ of the resource can be reassigned.

\paragraph{Incomplete distributions.}
An income table may report how many people fall in each bracket without revealing their individual incomes.
Such partial information can still give bounds on inequality \cite{banks2025bounds}.
Cowell shows how the bounds depend on what we know about incomes within each bracket \cite{cowell1991grouping}.
Jenkins et al.\ study incomes hidden above a reporting threshold and estimate inequality by imputing plausible values for those incomes \cite{jenkins2011censored}.
A blockchain list of the largest holdings leaves out small balances, often without even reporting how many there are.
One way to estimate them is to fit a power law to balances by rank \cite{zipf1949,kusmierz2022}.
The fit depends on the ranks used and the estimation method \cite{clauset2009}.
Our bounds require no assumption about the shape of the missing distribution.

The closest precedent for our capping calculation is the study of market concentration when only the largest firms' shares are known.
Nauenberg and coauthors estimate HHI from these shares \cite{nauenberg1997incomplete,nauenberg2004simulation}.
Naldi and Flamini derive interval bounds \cite{naldi2014interval,naldi2017censoring}.
Our power-sum calculation recovers their HHI bounds at $p=2$.
In the blockchain setting, even a complete list leaves open whether the recorded holdings belong to separate actors.

\paragraph{From a set of possible distributions to a certificate.}
Partial identification asks which values of a quantity are consistent with the observations and the assumptions we make \cite{manski2005,molinari2020,stoye2010}.
In our setting, even if every reported balance is exact, several completions of the list and several assignments to controllers may be possible.
Sampling introduces a separate uncertainty, as in the confidence intervals of Milad et al.\ for mining power estimated from observed blocks \cite{milad2024}.

For a fixed number of entries, Horodecki et al.\ characterize the most and least concentrated distributions within a given distance of an initial distribution \cite{horodecki2018approximate}.
They use the sum of absolute differences, so their radius is $2\rho$ in our notation.
Hanson and Datta give related bounds for entropy \cite{hanson2018entropy}.
On a complete list, the most concentrated distribution of Horodecki et al.\ gives our Shift maximum for HHI.
Their least concentrated distribution reallocates the removed share to the smallest existing holdings.
Allowing additional controllers can lower HHI further.
At a $5\%$ budget, this difference makes two more reversals possible in \cref{tab:validator-reversals}.

Our framework separates the effects of capping and attribution and shows how they interact in a single certificate.
For example, when the omitted count is unknown and the omitted share covers the budget, Merge and Shift give the same HHI maximum.
Their lower endpoints can still differ substantially.

\section{Conclusion}
\label{sec:conclusion}

The same observations may settle one question about decentralization and leave another open.
In the Bitcoin example, recovering every missing balance would barely change the HHI across records.
If just the two largest balances belonged to one owner and all others had separate owners, HHI would rise by about $31\%$.
For Gini, even a count of the missing balances can substantially narrow the range of possible values.

We therefore propose reporting each score with a certificate and making the assumptions about missing holdings and control explicit.
Varying one assumption at a time shows which conclusions the observations support and what additional evidence would settle the questions that remain open.

\clearpage
\bibliography{fc27_arxiv_references}
\clearpage
\appendix

\section{Additional metric definitions}
\label{app:other-metrics}

An HHI of $0.1$ is the value we would see with ten equal holdings.
We can therefore express this HHI as an \emph{effective number} of ten holders, even if the actual number is much larger.
\emph{Hill numbers} generalize this interpretation to other orders $q$ \cite{hill1973,jost2006}.
Let $z$ list the shares in decreasing order and let $\supp(z):=\{i:z_i>0\}$ index the positive holdings.
Then
\begin{equation}\label{eq:hill-def}
\Hill_q(z)=
\begin{cases}
|\supp(z)|, & q=0,\\
\exp(H(z)), & q=1,\\
\left(\sum_i z_i^q\right)^{1/(1-q)}, & q\in(0,\infty)\setminus\{1\},\\
1/z_1, & q=\infty.
\end{cases}
\end{equation}
Thus $\Hill_2=1/\HHI$. Higher $q$ gives more weight to large shares.
For $q>1$, power-sum endpoints translate to Hill-number endpoints by the decreasing transformation $S_q^{-1/(q-1)}$.
In particular, the Shift upper endpoint also gives a conservative lower bound under Merge:
\begin{equation}\label{eq:merge-hill-budget}
 \frac{1}{U_{\HHI}(x;\Shift(\rho))}\le L_{\Hill_2}(x;\Merge(\rho))\le U_{\Hill_2}(x;\Merge(\rho))=\Hill_2(x).
\end{equation}

\begin{corollary}[Smallest effective controller counts under joint uncertainty]\label{cor:joint-hill-lower}
For the observation and allocation $v^\star$ in \cref{thm:joint-gini-entropy},
\[
L_{\Hill_q}(O;\Shift(\rho))=\Hill_q(v^\star)
\qquad(0<q\le\infty).
\]
These minima are attained. When $\rho\le T_N$, they are also the Merge minima.
\end{corollary}
\begin{proof}
The proof of \cref{thm:composition} shows that $v^\star$ majorizes every feasible allocation after zero-padding.
Each $\Hill_q$, $q>0$, is Schur-concave and unchanged by adding zeros, so it is minimized at $v^\star$.
For $q=1$ this follows from the entropy minimum; for $q=\infty$ it follows from the largest-share maximum.
\Cref{lem:merge-capped-attainment} supplies the Merge allocation when $\rho\le T_N$.
\end{proof}

\section{Data and calculations for the empirical comparisons}
\label{app:additional-empirical}

\Cref{tab:case-study-design} lists the measurements, the additional assumptions and the conclusions each example supports.
The \href{https://github.com/NaitsabesMue/decentralization-calculator}{accompanying repository} contains the data, code and reproduction guide.
To check the Bitcoin majority calculation and the pairwise validator comparisons with exact fractions, run the following command from the repository root.
\begin{center}
\texttt{python3 -B review/verify\_arxiv\_examples.py}
\end{center}

\begin{table}[htbp]
\centering
\footnotesize
\caption{Observations and attribution assumptions in \cref{sec:empirical}. Each calculation refers to the population in the second column.}
\label{tab:case-study-design}
\setlength{\tabcolsep}{3pt}
\begin{tabularx}{\linewidth}{@{}>{\raggedright\arraybackslash}p{0.16\linewidth}*{3}{>{\raggedright\arraybackslash}X}@{}}
\toprule
Example & Holdings and total & Assumptions & What we calculate \\
\midrule
Bitcoin & Largest million records covering $93.136\%$ of dated supply & Unknown missing balances. External count for Gini only. & Bounds across records and, under Merge or Shift, across owners \\
\midrule
Ten stake distributions & All positive weights in each file divided by their sum & Independent assignments with the same budget per system & Reversible HHI orderings and robustness of threshold counts \\
\midrule
Ethereum & All active validators in the response, weighted by effective balance & A common withdrawal address identifies a common controller and distinct addresses identify distinct controllers & Exact values for the grouping and bounds when validators without an address can join groups \\
\bottomrule
\end{tabularx}
\end{table}

\subsection{Data sources and coverage}

\paragraph{Bitcoin.}
We sum the million reported balances in satoshis, the smallest unit of bitcoin. The total is $18{,}557{,}628.31566030$ BTC \cite{rphilippBitcoinTop1M2025}.
The release provides neither an extraction query nor a block identifier, so these calculations are conditional on the released records.
Four records list more than one address, and one address occurs in two records.
We therefore treat a record as one label. A separate count of addresses need not equal the number of balance records.

\paragraph{Ethereum.}
On 22 September 2026 at 12:53 UTC, we completed the download of validators with status \texttt{active} from the PublicNode Beacon API. We specified the state root from a saved finalized header for slot $15{,}271{,}392$.
The response contains $901{,}915$ validators, including $4{,}533$ classified as active and exiting, and $43{,}367{,}095$ ETH of effective balance.
The fixed root identifies the state requested from the public node, but the response is not independently authenticated against an Ethereum node under our control.
The artifact includes the validator fields needed to reconstruct the balances and withdrawal groups.
The grouping rule and its conditional interpretation as controller attribution are given in \cref{app:eth-withdrawal}.

\subsection{Bitcoin capping case study}
\label{sec:bitcoin-capping}

\begin{figure}[t]
\centering
\includegraphics[width=\linewidth]{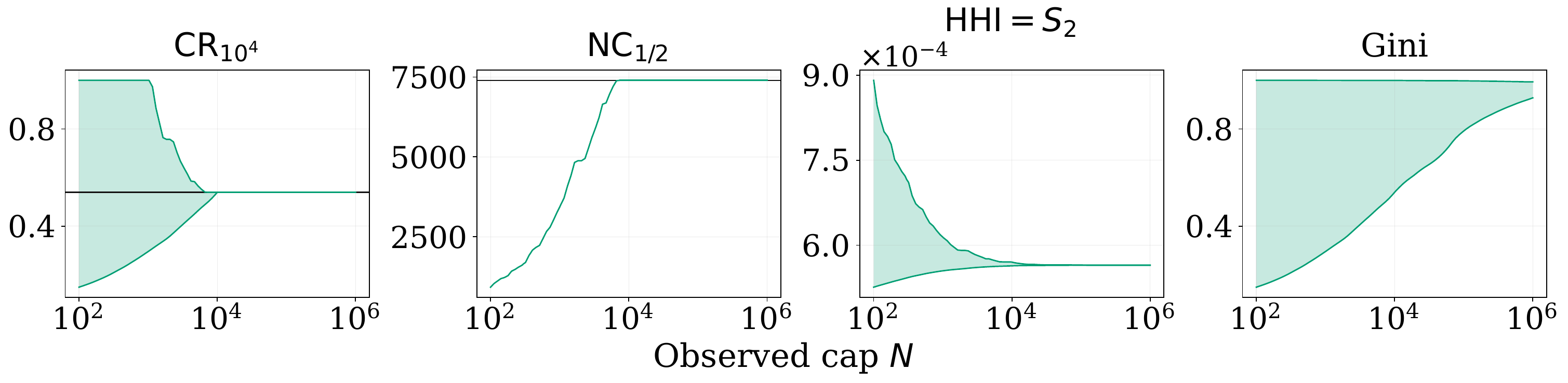}
\caption{Bitcoin certificates as the number of reported balances increases. All shares use the same dated supply. The bands for $\CR_{10^4}$ and HHI are sharp. Until the reported balances account for half the supply we plot only the finite lower bound for $\NC_{1/2}$. The Gini panel assumes 55 million positive balances in total.}
\label{fig:btc-capping-convergence}
\end{figure}

For each $N$, we retain the $N$ largest records and divide each balance by the same dated supply (\cref{fig:btc-capping-convergence}).
The list determines $\CR_{10^4}$ once $N\ge10^4$ and $\NC_{1/2}$ once $N\ge7{,}396$.
Before the reported balances reach half, $\NC_{1/2}$ has no finite upper bound in the model with arbitrarily small missing holdings (\cref{cor:cappedNC}).
A minimum of one satoshi per positive balance would impose a finite upper limit on their number.
At $N=10^6$ the last included balance is $0.9998$ BTC.
Filling as many omitted balances as possible to this level gives $1{,}367{,}929$ such balances and a remainder of $0.27013970$ BTC.
The HHI across records lies between approximately $0.000564857452$ and $0.000564860896$.
The interval has width approximately $3.4\cdot10^{-9}$, less than $0.001\%$ of its lower endpoint.
The two largest balances account for $1.248\%$ and $0.706\%$ of the supply.
Combining them costs $0.706\%$ and adds $2x_1x_2\approx0.000176$ to HHI, an increase of about $31\%$ for every completion.

For Gini we assume 55 million positive balances in total, so $M_N=55{,}000{,}000-N$.
At $N=10^6$, this leaves 54 million missing balances.
This scenario is motivated by an external count of addresses with positive balances \cite{bitinfochartsDistributionHistory2026}.
The release gives no corresponding count of positive balance records.

\FloatBarrier

\subsection{Joint Bitcoin certificate calculations}
\label{app:bitcoin-joint}
Let $h=(x_1,\ldots,x_N)$ contain the $N=10^6$ reported shares.
The HHI certificates in \cref{tab:empirical-certificates} use \cref{thm:composition} with the same supply denominator and no omitted count.

For the majority calculation in \cref{sec:bitcoin-attribution}, let $k=10^4$ and let $d=x_k$ be the share at rank $k$.
The six largest balances satisfy
\[
 \sum_{i=1}^{6}(x_i-d)>0.0417.
\]
We can therefore remove any $\rho\le0.04$ from these six balances while keeping each at least as large as $d$.
The largest recipient among the $k$ smallest listed balances satisfies
\[
 x_{N-k+1}+\frac{0.04}{k}<d.
\]
In BTC, each receives at most $79.701136$ on top of a balance below one, whereas rank $k$ holds more than $284$.
Since every omitted share is at most $x_N$, the largest $k$ balances after reassignment sum to exactly $\CR_k(h)-\rho$ for every completion.

Throughout the plotted range $0\le \rho\le1/3$ in \cref{fig:attribution-merge-shift}, the remaining reported share exceeds $1/2$ even after removing $\rho$.
We can therefore compute the half-supply crossing from the reported holdings.
The joint Shift intervals are
\[
\begin{aligned}
 \CR_{10^4}&\in[\CR_{10^4}(\HD(h,\rho)),\,\min\{1,\CR_{10^4}(h)+\rho\}],\\
 \NC_{1/2}&\in[\min\{j:\CR_j(h)+\rho\ge1/2\},\,\NC_{1/2}(\HD(h,\rho))].
\end{aligned}
\]
For the lower $\CR_{10^4}$ and upper $\NC_{1/2}$ endpoints, the missing and reassigned amounts can be divided into shares small enough to leave the relevant ranks unchanged (\cref{thm:joint-head}).
Merge preserves the observed lower bound on $\CR_{10^4}$ and upper bound on $\NC_{1/2}$.
For the other endpoints we use the Shift bounds.
All these Merge endpoints are sharp for $\rho\le T_N\approx0.0686392$.
For larger budgets, a feasible Merge first moves all omitted mass to the largest holding, then adds the smallest whole observed holdings that fit in the remaining budget.
At $\rho=0.10$ and $0.30$, this gives HHI $0.01306014$ and $0.09804944$, respectively. These values fall below the Shift maximum by less than $1.01\cdot10^{-8}$ and $1.09\cdot10^{-6}$, respectively.
Thus the displayed Merge upper bounds are very close to attainable values at those budgets, even without solving the exact subset problem.

\subsection{How the power-sum exponent affects the bounds}

\begin{figure}[t]
\centering
\includegraphics[width=\linewidth]{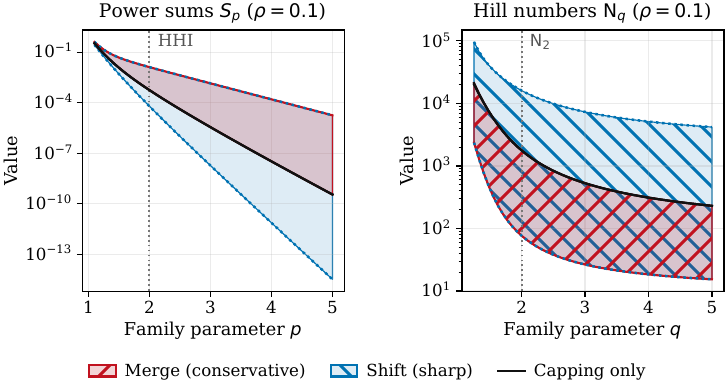}
\caption{Power sums $S_p$ (left) and effective numbers $\Hill_q=S_q^{1/(1-q)}$ (right) for the same Bitcoin records at $93.136\%$ coverage. At $\rho=0.10$, red shows conservative Merge bounds and blue with dotted boundaries shows sharp Shift bounds. Black gives the endpoints for capping alone. Grey marks $p=q=2$.}
\label{fig:family-parameter-sensitivity}
\end{figure}

In \cref{fig:family-parameter-sensitivity}, we keep the same million Bitcoin records and set the reassignment budget to $10\%$ for both models.
We vary the exponent to give the largest holdings more or less weight.
The left panel shows the conservative Merge bound and sharp Shift endpoints for power sums from \cref{thm:composition}.
The right panel expresses the same bounds as Hill numbers, the number of equal shares giving the same score.
At order two this is $1/\HHI$. As the order increases it approaches the reciprocal of the largest share.
Near order one, the number of holdings matters more because the Hill number approaches the exponential of Shannon entropy for each fixed distribution.

\FloatBarrier

\subsection{Validator-stake comparisons}
\label{app:validator-stake}

\paragraph{Inputs.}
We use the original stake weights from Motepalli and Jacobsen's ten validator files \cite[Table~III]{motepalli2025}.
We divide each positive entry in the \texttt{tokens} column by the sum of that column.
The filenames suggest December 2023 for Binance and Osmosis and October 2024 for Aptos, Axelar, Celestia, Celo, Cosmos, Injective, Polygon and Sui.
The article identifies Binance and Celestia as the older observations \cite[Sec.~IV-B]{motepalli2025}.
The files alone do not resolve this discrepancy.
We have not verified the state identifiers or completeness of the files against chain data.
We compute all orderings from the weights themselves.
For example, the published HHI values for Axelar and Osmosis both round to $0.020$, but their unrounded values differ.

\paragraph{Classifying HHI comparisons.}
For each of the 45 pairs, write $x$ and $y$ for the validator shares, ordered so that $\HHI(x)<\HHI(y)$.
At each budget in \cref{tab:validator-reversals}, we either construct allocations that reverse the order or show that an upper bound for $x$ lies strictly below a lower bound for $y$.

\paragraph{Whole holdings.}
Under Merge, $y$ can keep its original value and cannot go lower.
The Shift maximum for $x$ bounds every Merge value from above.
When this bound is below $\HHI(y)$, the initial order must hold.

Otherwise we search for a grouping of $x$ that gives a higher HHI than $\HHI(y)$.
We keep the largest holding and visit all other holdings in decreasing order, beginning at a chosen rank and returning to rank two after the smallest.
We merge a holding with the largest whenever it fits in the remaining budget.
We try each possible starting rank and retain the largest HHI found.
For example, at $5\%$ we can combine the Sui holdings at ranks 93 through 105 and rank 107 with rank one.
They account for $4.99775\%$ of the stake.

This search need not maximize HHI.
Its success gives a specific reversal, whereas failure alone would leave the comparison open.
For these data and the three stated budgets the search succeeds in every case left open by the upper bound.
This is why the Merge counts in \cref{tab:validator-reversals} are exact even though the upper bounds can be conservative.

\paragraph{Partial reassignment among existing controllers.}
The maximum for $x$ under Shift is attained by transferring from the smallest holdings to the largest (\cref{thm:shift-power}).
This uses only the original controllers.
To minimize HHI for $y$ on its original set of controllers, first check whether the uniform allocation is within the budget.
If so it is optimal.
Otherwise, reduce the largest shares to a common ceiling using $\HD(y,\rho)$ and redistribute the removed share to raise the smallest entries to a common floor \cite[Lemma~1]{horodecki2018approximate}.
Call the resulting vector $w$.

To check optimality in the second case, observe that every unit removed comes from a coordinate at the final maximum of $w$ and every unit added goes to a coordinate at its final minimum.
For any feasible allocation $z$ on these same coordinates,
\[
 w\cdot(y-z)\le \rho(\max_i w_i-\min_i w_i)=w\cdot(y-w).
\]
Indeed, at most $\rho$ moves from any coordinates to any others.
Thus $w\cdot(z-w)\ge0$, and expanding the squares gives
\[
 \HHI(z)-\HHI(w)=2w\cdot(z-w)+\|z-w\|_2^2\ge0.
\]
We compare this minimum with the attainable Shift maximum for $x$.

\paragraph{Allowing additional controllers.}
Let $r=\HD(y,\rho)$.
The infimum of HHI for $y$ is $S_2(r)$.
Sharing the removed stake equally among $K$ additional controllers gives an attainable value $S_2(r)+\rho^2/K$.
We can realize every reversal in the last column of \cref{tab:validator-reversals} with $K=100$ at $5\%$, $K=12$ at $10\%$ and $K=2$ at $15\%$.
Smaller values of $K$ may suffice.

At $5\%$, the largest possible Aptos HHI is about $0.016453$.
Among Axelar's original controllers the smallest HHI is $0.016567$.
Distributing the reassigned Axelar stake among 100 additional controllers gives an HHI of $0.016225$, reversing the order.

At the same budget, the largest Cosmos HHI is $0.04199200$.
The smallest Polygon HHI on the original controller set is $0.04204899$.
With 100 additional controllers the construction gives $0.04199062$, just below the Cosmos maximum.
We use exact fractions for all comparisons, including this small difference.

\paragraph{Other metrics at the same budget.}
\Cref{tab:ten-system-orderings} reports the number of strict orderings we can certify at $\rho=0.15$.
Three pairs tie at the observed one-third threshold, leaving 42 strict comparisons.
For the threshold counts, failure to certify a strict ordering need not imply a strict reversal.
The two counts may tie, and for Merge the bounds may also be conservative.

\begin{table}[htbp]
\centering
\small
\caption{Strict orderings that remain guaranteed at a hypothetical budget of $15\%$ of stake per system. Merge counts use conservative intervals and Shift counts use sharp intervals.}
\label{tab:ten-system-orderings}
\begin{tabular}{@{}lccc@{}}
\toprule
Metric & Strict observed pairs & Merge certified & Shift certified \\
\midrule
HHI & $45$ & $2$ & $0$ \\
$\NC_{1/3}$ & $42$ & $12$ & $2$ \\
$\NC_{2/3}$ & $45$ & $23$ & $11$ \\
\bottomrule
\end{tabular}
\end{table}

At $15\%$, only Aptos and Sui are guaranteed to retain a lower HHI than Polygon under Merge.
Each of the other 43 orderings can reverse.
Under Shift all 45 can reverse even with the original controller sets.
The alternative construction with two additional controllers gives a reversal margin greater than $0.0015$ for every pair.

\paragraph{Aptos and Polygon.}
The two files contain 180 and 105 positive weights, respectively.
\Cref{tab:published-hhi-comparison} gives the HHI certificates and one reversal in which every original controller retains a positive share.

\begin{table}[htbp]
\centering
\small
\caption{HHI at $\rho=0.15$. The last column shows a feasible Shift reversal on the original controller sets. We round point values to the nearest decimal shown and intervals outwards. Before rounding, the Merge bounds are conservative and the Shift bounds are sharp.}
\label{tab:published-hhi-comparison}
\setlength{\tabcolsep}{4pt}
\begin{tabular}{@{}lccc c@{}}
\toprule
& Validator HHI & Merge bounds & Shift interval & \shortstack{Shift example\\HHI} \\
\midrule
Aptos & $0.011018$ & $[0.011017,0.042118]$ & $[0.006864,0.042118]$ & $0.039630$ \\
Polygon & $0.050742$ & $[0.050742,0.103933]$ & $[0.029364,0.103933]$ & $0.031363$ \\
\bottomrule
\end{tabular}
\end{table}

The upper bound for Aptos under Merge is below the observed Polygon HHI, so the order is guaranteed.
The Shift example below keeps every holding positive.
Let $a$ and $p$ denote the sorted Aptos and Polygon shares and set $\rho=0.15$.
For Aptos, increase $a_1$ by $\rho$ and multiply every other share by $1-\rho/(1-a_1)$.
For Polygon, apply $\HD(p,\rho)$, which reduces its five largest shares, and add $\rho/100$ to each of the other 100 shares.
Both vectors remain positive, sum to one, and have labelled total variation exactly $\rho$ from their observations.
The resulting HHIs are $0.039630$ for Aptos and $0.031363$ for Polygon, reversing the observed order.
Identity attribution gives the original order, so both orders are feasible under Shift.
At $\rho=0.10$, the Aptos upper endpoint is below $0.026828$ and the Polygon lower endpoint exceeds $0.035040$. Both models preserve the ranking at that smaller budget.

For a threshold $\tau$ we count the fewest positive holdings whose sum reaches the exact fraction $\tau$ of the supplied stake.
\Cref{tab:published-threshold-comparison} gives the corresponding certificates.
\begin{table}[!htb]
\centering
\small
\caption{Threshold counts from positive validator weights at $\rho=0.15$. The Merge certificates are conservative and the Shift certificates are sharp.}
\label{tab:published-threshold-comparison}
\begin{tabular}{@{}llccc@{}}
\toprule
Threshold & Network & Observed count & Merge certificate & Shift certificate \\
\midrule
$1/3$ & Aptos & $22$ & $[10,22]$ & $[10,34]$ \\
      & Polygon & $4$ & $[2,4]$ & $[2,7]$ \\
$2/3$ & Aptos & $53$ & $[38,53]$ & $[38,72]$ \\
      & Polygon & $12$ & $[8,12]$ & $[8,18]$ \\
\bottomrule
\end{tabular}
\end{table}
\FloatBarrier
At each threshold the lower endpoint for Aptos exceeds the upper endpoint for Polygon, even under Shift.
We count positive holdings directly because rounded percentages in the source table need not identify the threshold crossing.
For example, the Aptos file contains 11 zero weights, and the 52 largest positive weights sum to only $0.6612$ of stake.
Reaching $2/3$ requires 53.
Our comparisons concern the original weights.
Evaluating the alternative voting weights proposed by Motepalli and Jacobsen would require maintaining a common attribution across voting rules.

\subsection{Breakdown budgets for validator comparisons}\label{app:breakdown}
We compute the boundary in \cref{eq:breakdown} separately for every strict pair of validator measurements.
For each candidate budget we compare the upper endpoint for the initially lower value with the lower endpoint for the initially higher value.
The intervals grow with $\rho$, which allows us to locate the first loss of strict separation by bisection.

For HHI under Shift, the upper endpoint increases strictly until it reaches one.
Indeed, moving even a small further amount from a remaining positive holding to a largest holding increases their sum of squares.
The lower endpoint is nonincreasing, and both endpoints vary continuously.
In these comparisons the two meet before the upper endpoint reaches one.
Consequently, a strict reversal is possible at every larger budget even when the lower endpoint at equality is unattained.
For threshold counts, all finite endpoints are attained and equality permits a tie.
We use exact fractions to compare the counts at each step.
For Merge, a conservative upper bound on concentration may lose separation too early, so the resulting budget is a lower bound on the true breakdown budget.

\Cref{tab:breakdown-budgets} summarizes the enclosing intervals computed for each pair, excluding initial ties.
\begin{table}[htbp]
\centering\small
\caption{Minimum, median and maximum budgets across initially strict pairs, as percentages of each system's stake. Shift breakdown budgets are rounded to the nearest $0.01$ percentage point. We round Merge guarantees down to retain valid lower bounds on the breakdown budgets.}
\label{tab:breakdown-budgets}
\begin{tabular}{@{}lccc@{}}
\toprule
Metric & Pairs & Shift breakdown & Merge guarantee \\
\midrule
HHI & 45 & $0.28\;/\;4.38\;/\;12.07$ & $0.64\;/\;6.83\;/\;17.28$ \\
$\NC_{1/3}$ & 42 & $0.03\;/\;6.29\;/\;17.28$ & $0.02\;/\;10.17\;/\;24.02$ \\
$\NC_{2/3}$ & 45 & $0.07\;/\;7.60\;/\;26.64$ & $1.05\;/\;15.95\;/\;44.82$ \\
\bottomrule
\end{tabular}
\end{table}

For Aptos--Polygon, the HHI breakdown budget under Shift is approximately $12.071169\%$. Under Merge the order is guaranteed through $17.286131\%$.
The Shift breakdown budgets for the one-third and two-thirds threshold orderings are approximately $17.2794\%$ and $25.6118\%$.
The reversals at $15\%$ in \cref{app:validator-stake} use finitely many explicit controllers; the HHI infimum used to locate a breakdown boundary may require increasingly many small controllers.

\subsection{Gini comparison from capped address lists}
\label{app:wealth-gini}
For June 2023, Juodis et al.\ report Gini coefficients of $0.6538$ for Bitcoin and $0.8457$ for Ethereum among the $10{,}000$ largest addresses in each network \cite[Sec.~4.4]{juodis2024}.
The lists cover about $56\%$ of Bitcoin's supply and over $83\%$ of Ethereum's.
The authors compare these values with the Gini coefficients for wealth in individual countries. They discuss the distinction between addresses and users and also compute HHI under different groupings.
We ask whether their observed ordering also holds across all positive addresses when the number of missing addresses is unknown.

In fact, for any fixed feasible capped observation with $T_N>0$ and no omitted-count bound, the Gini coefficient across all positive holdings has supremum one.
To see this, choose $0<\delta<T_N$, complete $T_N-\delta$ using finitely many shares at most $x_N$, and append $M$ shares of size $\delta/M$.
Let $v$ be the fixed finite part, with $n$ positive coordinates and mass $1-\delta$, and set $D(v):=\sum_{i<j}|v_i-v_j|$.
For sufficiently large $M$, the appended shares are smaller than every coordinate of $v$, so
\[
 G\bigl(v,\underbrace{\delta/M,\ldots,\delta/M}_{M}\bigr)
 =\frac{D(v)+M(1-\delta)-n\delta}{n+M}
 \longrightarrow 1-\delta.
\]
Letting $\delta\downarrow0$ proves the assertion.
Suppose both lists omit a positive share and we can complete the lists independently.
Fix any finite completion of the first list. Its Gini is strictly below one, so we can complete the second list to give a higher Gini.
Exchanging the roles of the lists gives the opposite ordering.
Thus either network can have the higher Gini across all positive addresses, even before we consider ownership.
Country comparisons additionally require comparable populations and ownership conventions.

\subsection{HHI comparison from capped address lists}
\label{app:wealth-hhi}
For the same lists, Juodis et al.\ report an HHI of $18.97$ for Bitcoin and $693.8$ for Ethereum \cite[Table~4]{juodis2024}.
They divide each balance by the sum of the listed balances.
Their HHI on the $0$--$10{,}000$ scale equals the sum of these squared shares multiplied by $10{,}000$.
Write $h$ for that HHI on our $0$--$1$ scale, and $C$ for the fraction of the full supply held by the listed addresses.
Assuming the reported addresses have the largest balances, the full address-level HHI lies between $C^2h$ and $h$. The listed addresses contribute $C^2h$, and adding the smaller omitted balances cannot make the distribution more concentrated than the normalized list.
Indeed, with $c$ the smallest listed share and $s$ the sum of squared listed shares, $s\ge cC$ and the full HHI is at most $s+c(1-C)\le s/C\le s/C^2=h$.
Taking the published summaries as inputs and allowing nearest rounding gives
\[
 \HHI_{\mathrm{BTC}}\le 0.0018975,
 \qquad
 \HHI_{\mathrm{ETH}}>0.83^2(0.069375)=0.0477924375.
\]
The Bitcoin upper bound also implies $x_1\le\sqrt{0.0018975}<0.043562$.
By \cref{cor:merge-HHI}, a full-distribution Merge budget $\rho=0.15$ therefore gives the conservative Bitcoin upper bound $0.0018975+2(0.15)(0.043562)+0.15^2=0.0374661$.
This remains below the Ethereum lower bound, which Merge cannot reduce, so the HHI ordering survives the assumed $15\%$ budget.
More generally, this guarantee holds whenever
\[
\rho<\sqrt{0.043562^2+0.0477924375-0.0018975}-0.043562
\approx0.17505315.
\]
Thus the published summaries certify the ordering below a $17.5053\%$ Merge budget.
The underlying address lists might support a larger budget because we used only bounds derived from the published summaries.

\FloatBarrier

\section{What a capped list establishes about labels}
\label{sec:capping}

Here we keep the labels separate and vary only the missing holdings.
Can the omitted share alone bound the width of the certificate, regardless of how many holdings are missing?
The results below give the bounds used in \cref{sec:observation-results}. \Cref{app:capping-proofs} gives the proofs.

\begin{definition}[Uniform control by omitted mass]\label{def:coverage}
The uncertainty in metric $M$ is \emph{uniformly controlled by omitted mass} if a nonnegative function $\omega$, with $\omega(t)\to0$ as $t\downarrow0$, satisfies, for every $n\ge2$, $x\in\Delta_n^\downarrow$, and $1\le N<n$,
\begin{equation}\label{eq:coverage-convergence}
 \diam\, \Iset_M\bigl(O_N(x);\IdAttr\bigr)
 \le \omega(T_N).
\end{equation}
\end{definition}

\subsection{Concentration ratios}

\begin{proposition}[Top-$N$ concentration ratios]\label{thm:capped-CR}
Let $x=(x_1,\dots,x_n)\in\Delta_n^\downarrow$, $N<n$, and $k\ge1$ be an integer; write $O:=O_N(x)$ and $O^+:=O_N^+(x)$.
Then:
\begin{enumerate}[(a)]
    \item If $k\le N$, $L_{\CR_k}\bigl(O;\IdAttr\bigr)=U_{\CR_k}\bigl(O;\IdAttr\bigr)=\sum_{i=1}^k x_i$.
    \item If $k>N$, then from observation $O$, without knowing the number of omitted holdings,
    \begin{equation}\label{eq:capped-cr-mass}
    \begin{aligned}
    L_{\CR_k}\bigl(O;\IdAttr\bigr)&=\sum_{i=1}^N x_i,\\
    U_{\CR_k}\bigl(O;\IdAttr\bigr)&=\sum_{i=1}^N x_i+\min\{T_N,(k-N)x_N\}.
    \end{aligned}
    \end{equation}
    \item If $k>N$ and the richer observation $O^+$ is available, let $j:=\min\{k-N,M_N\}$. Then
    \begin{equation}\label{eq:capped-cr-count}
    \begin{aligned}
    L_{\CR_k}\bigl(O^+;\IdAttr\bigr)&=\sum_{i=1}^N x_i+\frac{j}{M_N}T_N,\\
    U_{\CR_k}\bigl(O^+;\IdAttr\bigr)&=\sum_{i=1}^N x_i+\min\{T_N,j x_N\}.
    \end{aligned}
    \end{equation}
\end{enumerate}
\end{proposition}

\subsection{Threshold counts}
When the reported holdings fall short of the threshold, knowing how many are missing gives a finite upper bound on the number required.

\begin{corollary}[Threshold count under capping]\label{cor:cappedNC}
Let $x\in\Delta_n^\downarrow$, $N<n$, $\tau\in(0,1]$, $P_N:=\sum_{i=1}^N x_i$, $O:=O_N(x)$, and $O^+:=O_N^+(x)$.
Then:
\begin{enumerate}[(a)]
    \item If $P_N\ge \tau$, then $L_{\NC_\tau}\bigl(O;\IdAttr\bigr)=U_{\NC_\tau}\bigl(O;\IdAttr\bigr)=\NC_\tau(x)$.
    \item If $P_N<\tau$ and only $O$ is observed, then
    \begin{equation}\label{eq:capped-nc-mass}
    \begin{aligned}
    L_{\NC_\tau}\bigl(O;\IdAttr\bigr)
    &= N+\left\lceil\frac{\tau-P_N}{x_N}\right\rceil,
    U_{\NC_\tau}\bigl(O;\IdAttr\bigr)&=+\infty.
    \end{aligned}
    \end{equation}
    \item If $P_N<\tau$ and $O^+$ is observed, then with $\delta:=\tau-P_N$,
    \begin{equation}\label{eq:capped-nc-count}
    \begin{aligned}
    L_{\NC_\tau}\bigl(O^+;\IdAttr\bigr)
    &=
    \begin{cases}
    N+\left\lceil\delta/x_N\right\rceil, & \tau<1,\\
    N+M_N, & \tau=1,
    \end{cases}\\
    U_{\NC_\tau}\bigl(O^+;\IdAttr\bigr)
    &=N+\left\lceil\frac{M_N\delta}{T_N}\right\rceil.
    \end{aligned}
    \end{equation}
\end{enumerate}
\end{corollary}

\subsection{Power sums and count-sensitive metrics}

The following proposition extends the HHI bounds of Naldi and Flamini \cite{naldi2014interval,naldi2017censoring} to all power sums of order $p>1$.
\begin{proposition}[Power sums under capping]\label{thm:Spcap}
Fix $p>1$.
For every $x\in\Delta_n^\downarrow$ and $N<n$, write $c:=x_N$, $T:=T_N$,
\begin{equation}\label{eq:tail-packing}
 Q_N:=\left\lfloor T/c\right\rfloor,
 \qquad R_N:=T-Q_Nc\in[0,c).
\end{equation}
Then
\begin{equation}\label{eq:capped-sp-endpoints}
\begin{aligned}
 L_{S_p}\bigl(O_N(x);\IdAttr\bigr)&=\sum_{i=1}^N x_i^p,\\
 U_{S_p}\bigl(O_N(x);\IdAttr\bigr)&=\sum_{i=1}^N x_i^p + Q_N c^p + R_N^p
 \le \sum_{i=1}^N x_i^p + T_N^p.
\end{aligned}
\end{equation}
Thus omitted mass controls the uncertainty with $\omega(t)=t^p$; the HHI width is at most $T_N^2$.
\end{proposition}

The upper endpoint fills $Q_N$ missing holdings to the limit $c$ and assigns any positive remainder to one more label.
Dividing the omitted share into increasingly many equal holdings gives the lower endpoint in the limit.
For Gini and entropy, a small omitted share alone offers no such guarantee (\cref{prop:gini-cap,prop:entropy-cap}).
With a known count, \cref{prop:gini-count} gives the sharp Gini endpoints.

\section{Attribution uncertainty with a complete observation}
\label{sec:static}

Here we know every label's share, so $\Xset(x)=\{x\}$.
The following results give the bounds used for the ten validator files in \cref{sec:validators}. \Cref{app:static-proofs} gives the proofs.

\subsection{Merge}
Grouping labels cannot decrease a concentration ratio or increase a threshold count.
Leaving all labels separate therefore attains one endpoint for each metric.
The results for Shift bound the other endpoint.

\begin{theorem}[Concentration ratios and threshold counts under Merge]\label{thm:merge-head}
Let $x\in\Delta_*$, $\rho\in[0,1]$, $k\ge1$, and $\tau\in(0,1]$.
Then
\[
L_{\CR_k}(x;\Merge(\rho))=\CR_k(x),\qquad
U_{\CR_k}(x;\Merge(\rho))\le\min\{1,\CR_k(x)+\rho\},
\]
and
\[
\begin{aligned}
L_{\NC_\tau}(x;\Merge(\rho))
&\ge\min\{j\ge1:\CR_j(x)+\rho\ge\tau\},\\
U_{\NC_\tau}(x;\Merge(\rho))&=\NC_\tau(x).
\end{aligned}
\]
The inequalities are conservative bounds; Merge need not attain them because it combines only whole holdings.
\end{theorem}

The theorem below shows that the largest power sum can be found by choosing which whole holdings to merge with the largest holding.
\begin{theorem}[Power sums under Merge]\label{thm:merge-power}
Let $x=(x_1,\ldots,x_m)\in\Delta_*$, $p>1$, and $\rho\in[0,1]$.
For $D\subseteq\{2,\ldots,m\}$, put $s_D:=\sum_{i\in D}x_i$, and let $a:=\min\{\rho,1-x_1\}$.
The sharp endpoints and a conservative upper bound are
\begin{equation}\label{eq:merge-sp-endpoints}
\begin{aligned}
 L_{S_p}(x;\Merge(\rho))&=S_p(x),\\
 U_{S_p}(x;\Merge(\rho))
 &=S_p(x)+\max_{\substack{D\subseteq\{2,\ldots,m\}\\s_D\le\rho}}
 \left((x_1+s_D)^p-x_1^p-\sum_{i\in D}x_i^p\right)\\
 &\le S_p(x)+(x_1+a)^p-x_1^p.
\end{aligned}
\end{equation}
\end{theorem}

\begin{corollary}[HHI under Merge]\label{cor:merge-HHI}
Let $x\in\Delta_*$, $\rho\in[0,1]$, and $a:=\min\{\rho,1-x_1\}$.
\begin{equation}\label{eq:merge-hhi-budget}
 L_{\HHI}(x;\Merge(\rho))=\HHI(x),\qquad U_{\HHI}(x;\Merge(\rho))\le \HHI(x)+2ax_1+a^2.
\end{equation}
\end{corollary}

An exact calculation can check all $2^{m-1}$ subsets of holdings available to merge with the largest holding.
For integer resource weights, dynamic programming can instead find the smallest sum $\sum_{i\in D}x_i^p$ for each attainable total $s_D$.
For large lists both approaches can be costly.
The Shift upper endpoint below gives a conservative upper bound for Merge at least as tight as the last line of \cref{eq:merge-sp-endpoints}.
In \cref{app:validator-stake} we combine this bound with explicit groupings to decide individual comparisons.

Merge permits only finitely many groupings of a complete observation, so its Gini and entropy endpoints are attained.
Entropy cannot increase when holdings are combined; its upper endpoint is the observed value.
Gini may increase or decrease because combining holdings also changes the number of controllers.

\subsection{Shift}

For a complete list, the most concentrated allocation under Shift can be constructed using only the original controllers.
In the opposite direction, allowing additional controllers can change the lower endpoint.
The formulas use $\HD$ and $\SD$ from \cref{def:residual-operators}.

\begin{theorem}[Concentration ratios and threshold counts under Shift]\label{thm:shift-head}
Let $x\in\Delta_*$. For every integer $k\ge1$, $\rho\in[0,1]$, and $\tau\in(0,1]$,
\begin{equation}\label{eq:shift-cr-endpoints}
\begin{aligned}
\sup_{w\in\W_{\Shift(\rho)}(x)}\CR_k(w)&=\min\{1,\CR_k(x)+\rho\},\\
\inf_{w\in\W_{\Shift(\rho)}(x)}\CR_k(w)&=\CR_k(\HD(x,\rho)),
\end{aligned}
\end{equation}
where the lower endpoint is an infimum when the removed mass is fragmented into negligible new labels.
Consequently,
\begin{equation}\label{eq:shift-nc-lower}
\inf_{w\in\W_{\Shift(\rho)}(x)}\NC_\tau(w)=\min\{k:\CR_k(x)+\rho\ge\tau\}.
\end{equation}
Under the unrestricted finite-extension Shift model, if $\rho>0$ and $\tau>1-\rho$, the supremum of $\NC_\tau$ is $+\infty$.
Otherwise it is $\NC_\tau(\HD(x,\rho))$.
On a fixed finite controller universe, the least concentrated approximation in \cite{horodecki2018approximate} gives the corresponding finite endpoint.
\end{theorem}

\begin{theorem}[Power sums under Shift]\label{thm:shift-power}
Let $x\in\Delta_*$, $p>1$, and $\rho\in[0,1]$, and set
\begin{equation}\label{eq:shift-ay}
a:=\min\{\rho,1-x_1\},\qquad y:=(x_2,x_3,\ldots).
\end{equation}
Under Shift,
\begin{equation}\label{eq:shift-sp-upper}
\sup_{w\in\W_{\Shift(\rho)}(x)}S_p(w)
=(x_1+a)^p+S_p(\SD(y,a)),
\end{equation}
and the sharp lower infimum is
\begin{equation}\label{eq:shift-sp-lower}
\inf_{w\in\W_{\Shift(\rho)}(x)}S_p(w)=S_p(\HD(x,\rho)).
\end{equation}
In particular,
\begin{equation}\label{eq:shift-sp-envelope}
\sup_{w\in\W_{\Shift(\rho)}(x)}S_p(w)
\le S_p(x)+(x_1+a)^p-x_1^p.
\end{equation}
\end{theorem}

\begin{corollary}[HHI under Shift]\label{cor:shift-HHI}
Let $x\in\Delta_*$ and $\rho\in[0,1]$, and set $a:=\min\{\rho,1-x_1\}$ and $y:=(x_2,x_3,\ldots)$.
\begin{equation}\label{eq:shift-hhi-certificate}
\begin{aligned}
L_{\HHI}(x;\Shift(\rho))&=S_2(\HD(x,\rho)),\\
U_{\HHI}(x;\Shift(\rho))&=(x_1+a)^2+S_2(\SD(y,a))\\
&\le\HHI(x)+2ax_1+a^2.
\end{aligned}
\end{equation}
When $\rho\le1-x_1$, $a=\rho$ and the additive term is $2\rho x_1+\rho^2$.
\end{corollary}

Since the effective number of holders at order two is the reciprocal of HHI, the HHI bounds above also give its endpoints (\cref{app:other-metrics}).
With a positive Shift budget and no limit on additional controllers, Gini can approach one and entropy is unbounded (\cref{prop:gini-shift,prop:entropy-shift}).

\section{Further assumptions and sharpness of the bounds}
\label{app:supporting-notes}

\subsection{Uncertain denominator}
\label{app:denominator}
We may know the largest balances but have several plausible estimates of the total supply.
Let $a_1\ge\cdots\ge a_N>0$ denote the reported balances and $A_N:=\sum_{i\le N}a_i$ their sum.
Assume some supply is missing and write $\mathcal D\subset(A_N,\infty)$ for the totals consistent with the evidence.
For each $D\in\mathcal D$, define
\begin{equation}\label{eq:denominator-observation}
 O_N(D):=\left(a_1/D,\ldots,a_N/D,\,1-A_N/D\right),
 \qquad
 \Xset(O;\mathcal D):=\bigcup_{D\in\mathcal D}\Xset(O_N(D)).
\end{equation}
The sharp certificate uses the infimum and supremum of the metric over all completions in this union and their allowed attributions.

\subsection{Alias-count caps}
\label{app:alias-cap}
An alias-count cap bounds how many labels one controller can hold.
The results below use this assumption without imposing a Merge reassignment bound.
Fix a complete label vector $x=(x_1,\dots,x_m)$ with $x_1\ge \cdots \ge x_m>0$ and $\sum_{i=1}^m x_i=1$.
For a partition $\pi$ of the $m$ labels, write $C_\pi(x)$ for the controller shares as in \cref{def:merge}.

\begin{definition}[Alias-count cap]\label{def:Ws}
Fix $s\in\N$, $s\ge 1$.
A partition $\pi$ is \emph{$s$-admissible} if every group $B\in\pi$ satisfies $|B|\le s$.
Define
\[
 \W_s(x):=\{C_\pi(x): \pi\text{ is $s$-admissible}\}.
\]
For this model, write
\[
\Iset_M(O;s):=\{M(w):z\in\Xset(O),\ w\in\W_s(z)\};
\]
its endpoints are denoted $L_M(O;s)$ and $U_M(O;s)$.
\end{definition}

\begin{proposition}[Metrics under an alias-count cap]\label{thm:Hill}
For every complete label vector $x$ and every $s\ge 1$:
\begin{enumerate}[(a)]
\item For every $k\ge 1$,
\[
 L_{\CR_k}(x;s)=\CR_k(x),
 \qquad
 U_{\CR_k}(x;s)=\CR_{sk}(x).
\]
\item For every $\tau\in(0,1]$,
\[
 L_{\NC_\tau}(x;s)=\left\lceil\frac{\NC_\tau(x)}{s}\right\rceil,
 \qquad
 U_{\NC_\tau}(x;s)=\NC_\tau(x).
\]
\item For every $q>1$,
\[
L_{S_q}(x;s)=S_q(x),
\qquad
U_{S_q}(x;s)\le s^{q-1}S_q(x).
\]
In particular,
\[
L_{\HHI}(x;s)=\HHI(x),
\qquad
U_{\HHI}(x;s)\le s\,\HHI(x).
\]
\item For entropy,
\[
H(x)-\log s\le H(w)\le H(x)
\qquad\text{for every }w\in\W_s(x).
\]
\item For Hill numbers,
\[
 \frac{\Hill_q(x)}{s}\le L_{\Hill_q}(x;s)\le U_{\Hill_q}(x;s)=\Hill_q(x)
 \qquad\text{for every }q\in(0,\infty],
\]
\[
 L_{\Hill_0}(x;s)=\left\lceil\frac{\Hill_0(x)}{s}\right\rceil,
 \qquad
 U_{\Hill_0}(x;s)=\Hill_0(x).
\]
This factor-$s$ bound is sharp in general.
\end{enumerate}
\end{proposition}

\begin{proposition}[Capping with an alias-count cap]\label{prop:alias-cap-capping}
Let $O:=O_N(x)$ and assume that each controller has at most $s$ labels.
For every $k\ge1$,
\begin{equation}\label{eq:composition-head}
\begin{aligned}
L_{\CR_k}(O;s)&=\sum_{i=1}^{\min\{k,N\}}x_i,\\
U_{\CR_k}(O;s)&=
\begin{cases}
\CR_{sk}(x), & sk\le N,\\
\sum_{i=1}^N x_i+\min\{T_N,(sk-N)x_N\}, & sk>N.
\end{cases}
\end{aligned}
\end{equation}
Thus once $N\ge sk$, capping adds no ambiguity to $[\CR_k(x),\CR_{sk}(x)]$.
\end{proposition}

\subsection{Why grouping increases concentration}
The sum of the $k$ largest entries of a vector is its \emph{sorted prefix sum} of length $k$.
For nonnegative vectors with the same total, $u$ \emph{majorizes} $v$, written $u\succ v$, when every such sum for $u$ is at least the corresponding sum for $v$.
Append zeros to the shorter vector when necessary.
A symmetric function is \emph{Schur-convex} if it cannot decrease under this ordering and \emph{Schur-concave} if it cannot increase.
In particular, for convex $\phi$ with $\phi(0)=0$, $u\succ v$ implies $\sum_i\phi(u_i)\ge\sum_i\phi(v_i)$ \cite[Chs.~1,3]{marshall2011majorization}.

\begin{lemma}[Coarsening is a majorization step]\label{lem:merge-majorization}
If $w=C_\Pi(x)$ for a partition $\Pi$, then $w$ majorizes $x$.
Equivalently,
\[
\CR_k(w)\ge \CR_k(x)
\qquad\text{for every }k\ge 1.
\]
\end{lemma}

\subsection{Gini and entropy when the number of holdings varies}
\label{app:count-sensitive}

\begin{proposition}[Tail mass does not uniformly control Gini]\label{prop:gini-cap}
There is no function $\omega:[0,1]\to[0,\infty)$ with $\omega(t)\to0$ as $t\downarrow0$ such that
\begin{equation}\label{eq:gini-cap-negative}
\diam\,\Iset_G\bigl(O_N(x);\IdAttr\bigr)\le\omega(T_N)
\end{equation}
for every $x\in\Delta_n^\downarrow$ and $N<n$.
\end{proposition}

\begin{proposition}[Entropy and tail mass]\label{prop:entropy-cap}
There is no function $\omega:[0,1]\to[0,\infty)$ with $\omega(t)\to0$ as $t\downarrow0$ such that
\begin{equation}\label{eq:entropy-cap-negative}
\diam\,\Iset_H\bigl(O_N(x);\IdAttr\bigr)\le\omega(T_N)
\end{equation}
for every $x\in\Delta_n^\downarrow$ and $N<n$.
For every fixed omitted mass in $(0,1/2)$, some observation with an unknown number of omitted holdings has $U_H=+\infty$.
\end{proposition}

\begin{proposition}[Approximating Gini values under an alias-count cap]\label{prop:gini-s}
For every integer $s\ge 2$ and every $\varepsilon>0$, there exists a complete label vector $x$ such that for every
$g\in [0,\,(s-1)/s-\varepsilon]$ there exists $w\in\W_s(x)$ with $|G(w)-g|\le \varepsilon$.
In particular, $\diam\,\Iset_G(x;s)\ge (s-1)/s-2\varepsilon$.
\end{proposition}

\begin{proposition}[Gini under Shift with unrestricted controller count]\label{prop:gini-shift}
For every complete vector $x$ of provisional controller shares and every $\rho\in(0,1]$,
\[
U_G(x;\Shift(\rho))=1.
\]
For $x=(1)$ the sharp interval hull is $[0,1]$ for every positive budget, however small.
\end{proposition}

\begin{proposition}[Entropy is unbounded under Shift]\label{prop:entropy-shift}
For every complete vector $x$ of provisional controller shares and every $\rho\in(0,1]$,
\[
U_H(x;\Shift(\rho))=+\infty.
\]
\end{proposition}

Limiting the number of possible controllers bounds entropy, but the intervals for Gini and entropy may still be wide.
For instance, we omit zero shares when evaluating Gini, so $G(1)=0$ while $G(1-\varepsilon,\varepsilon)=1/2-\varepsilon$ for $0<\varepsilon<1/2$.
Even a very small share assigned to a second controller can therefore change Gini substantially.
A minimum stake per validator, such as the $32$ ETH activation threshold \cite{eip7251}, places no lower bound on an individual investor's share under Shift.

\begin{proposition}[Gini with known $M_N$]\label{prop:gini-count}
Fix a complete label vector $x=(x_1,\dots,x_n)$ and $N<n$.
Let $M_N:=n-N$ and define
\[
 D_N:=\sum_{1\le i<j\le N}(x_i-x_j).
\]
Write
\[
Q_N=\left\lfloor \frac{T_N}{x_N}\right\rfloor,
\qquad
R_N=T_N-Q_Nx_N,
\qquad
0\le R_N<x_N,
\]
and define the capped tail--tail supremum
\[
E_N^{\max}:=x_NQ_N(M_N-Q_N)+R_N(M_N-1-2Q_N).
\]
Then every completion $z\in\Xset\bigl(O_N^+(x)\bigr)$ satisfies
\[
 G(z)\in
 \left[
 \frac{D_N+M_N(1-T_N)-NT_N}{n},
 \frac{D_N+M_N(1-T_N)-NT_N+E_N^{\max}}{n}
 \right].
\]
With the positive-tail convention $y_j>0$, the upper endpoint is a supremum and may be approached rather than attained when the extremizer would assign zero mass to some omitted labels.
Consequently,
\[
 \diam\, \Iset_G\bigl(O_N^+(x);\IdAttr\bigr)
 \le T_N.
\]
\end{proposition}

\paragraph{Gini in \cref{ex:missing-holdings}.}
For observed shares $(0.50,0.20,0.15)$ and omitted mass $0.15$, the observed pairwise differences sum to $D_N=0.70$.
For any fixed number $M\ge1$ of omitted positive balances, \cref{prop:gini-count} gives the sharp interval
\[
 \left[\frac{0.85M+0.25}{M+3},\frac{M+0.10}{M+3}\right].
\]
The lower endpoint increases with $M$ and is minimized at $M=1$, giving $0.275$.
The upper endpoint approaches one as $M$ grows.
Allowing every omitted count therefore gives the sharp certificate $[0.275,1]$.
For each fixed $M$, the upper endpoint is approached by placing almost all omitted mass in one address and dividing the remainder among the other $M-1$ addresses; for $M=1$ both endpoints are attained.
With $M=2$, the interval is $[0.39,0.42]$: equal omitted balances of $0.075$ attain the lower endpoint, while omitted balances $(0.15-\varepsilon,\varepsilon)$ approach the upper endpoint as $\varepsilon\downarrow0$.

\paragraph{HHI in \cref{ex:missing-holdings}.}
The completion $(0.50,0.20,0.15,0.15)$ permits merging both $0.15$ holdings into the $0.50$ holding at cost $0.30$.
This gives $(0.80,0.20)$ and HHI $0.6800$.
The Shift upper endpoint in \cref{thm:composition} is also $0.6800$, so this feasible merge attains the Merge maximum.
The lower endpoint remains $0.3125$. To approach it, use a different controller for each address and split the omitted share equally among increasingly many addresses.
For Shift, \cref{thm:composition} gives
\[
\begin{aligned}
 L_{\HHI}&=0.20^2+0.20^2+0.15^2=0.1025,\\
 U_{\HHI}&=0.80^2+0.20^2=0.6800.
\end{aligned}
\]
The upper endpoint is attained from the completion $(0.50,0.20,0.15,0.15)$ by reassigning both $0.15$ holdings to the largest controller.
For the lower endpoint, divide the omitted $0.15$ among $n$ addresses, reduce the observed $0.50$ share to $0.20$, and divide the reassigned $0.30$ among $n$ additional controllers.
The total variation distance is $0.30$ and HHI is $0.1025+((0.15)^2+(0.30)^2)/n$, which tends to $0.1025$.

\subsection{How much narrower could the bounds be?}
\label{app:optimal-bounds}
Can we guarantee narrower certificates without further information?
We first vary the omitted share, then the amount reassigned, and finally let the omitted share tend to zero while keeping the reassignment budget fixed.

\begin{theorem}[Worst-case sharpness of the power-sum bounds]\label{thm:optimal-Sp}
Fix $p>1$.
\begin{enumerate}[(a)]
    \item \emph{Capping layer.}
    For every $\varepsilon\in(0,1/2]$, there exist $x$ and $N$ with omitted mass $T_N=\varepsilon$ such that $\diam\, \Iset_{S_p}\bigl(O_N(x);\IdAttr\bigr)= \varepsilon^p$.
    In particular, no interval-valued report that always contains the identified set can achieve worst-case width $o(T_N^p)$ as $T_N\downarrow 0$.
    \item \emph{Merge layer.}
    For every $\rho\in[0,1]$, every complete observation has Merge interval width at most $B_p(\rho):=1-(1-\rho)^p$.
    For every $\eta>0$, some complete observation has width at least $B_p(\rho)-\eta$.
    In particular, no interval-valued report that always contains the identified set can achieve worst-case width $o(\rho)$ as $\rho\downarrow0$.
    \item \emph{Composed layers.}
    For every $\rho\in(0,1)$ and every $\eta>0$, there exists $\varepsilon_0>0$ such that for every $\varepsilon\in(0,\varepsilon_0]$ there exist $x$ and $N$ with $T_N=\varepsilon$ such that $\diam\, \Iset_{S_p}\bigl(O_N(x);\Merge(\rho)\bigr)\ge B_p(\rho)-\eta$.
    Thus, for fixed $\rho$, the worst-case width tends to $B_p(\rho)$ as $T_N\downarrow0$. This does not identify the leading correction in $T_N$ or a joint limit as both budgets vanish.
\end{enumerate}
\end{theorem}

\begin{theorem}[Optimality of the Hill-number factor bound]\label{thm:optimal-Hill}
For every $q\in(0,\infty]$ and every integer $s\ge 2$, there exists a complete label vector $x$ such that
\[
L_{\Hill_q}(x;s)=\frac{\Hill_q(x)}{s}.
\]
Hence the factor-$s$ bound in \cref{thm:Hill} is exactly attained and no tighter universal factor is possible.
\end{theorem}

\section{Ethereum withdrawal-address grouping and Merge certificates}
\label{app:eth-withdrawal}
\label{app:ethereum-merge-shift}

This appendix derives the metric values and conditional intervals for the Ethereum example.
The data and their limitations are described in \cref{app:additional-empirical}; all shares use the included effective balance as denominator.
No minimum controller share is assumed: validator balance rules do not impose such a minimum on controllers.

\paragraph{The observable grouping.}
Let $x^{\mathrm{val}}$ contain the included validators' effective-balance shares, indexed by validator label and sorted only for metric evaluation.
Credentials of types \texttt{0x01} and \texttt{0x02} contain an execution withdrawal address; type \texttt{0x00} does not \cite{ethcapellawithdrawals,eip7251}.
The partition $\Pi_W$ groups validators sharing that address across both address-bearing types and leaves each \texttt{0x00} validator as a singleton.
Retain group labels in $\widetilde z^W$ and sort only for metric evaluation:
\[
 \widetilde z^W=\bigl(x^{\mathrm{val}}(B)\bigr)_{B\in\Pi_W},
 \qquad z^W=\sort(\widetilde z^W)=C_{\Pi_W}(x^{\mathrm{val}}).
\]
For $\CR_k$ and $\NC_\tau$, the fixed-partition values are $\CR_k(z^W)$ and $\NC_\tau(z^W)$.
For HHI, \cref{eq:merge-power-identity} gives
\[
\HHI(z^W)
=
\HHI(x^{\mathrm{val}})
+
\sum_{B\in\Pi_W}
\left(
\bigl(x^{\mathrm{val}}(B)\bigr)^2-\sum_{i\in B}\bigl(x_i^{\mathrm{val}}\bigr)^2
\right).
\]
For this partition, retain a largest validator holding in each group and sum the holdings reassigned to it.
The reassigned effective balance is $39{,}414{,}513$ ETH, so $R_{x^{\mathrm{val}}}(\Pi_W)=39{,}414{,}513/43{,}367{,}095\approx0.908858$.
Using only this bound and the validator vector gives the conservative Merge HHI upper bound $0.826113$ via \cref{lem:merge-shift-nesting,cor:shift-HHI}.
Evaluating the known groups gives HHI $0.053245$ instead. Interpreting this value requires a further assumption about control.

\paragraph{The attribution assumption.}
Assume that each validator has one controller and that two validators with recorded withdrawal addresses share a controller if and only if those addresses coincide.
The validators without a recorded withdrawal address carry $285{,}126$ ETH, giving an unresolved share $\rho_{00}=285{,}126/43{,}367{,}095\approx0.006575$.
Starting from $\widetilde z^W$, each unresolved validator may join a withdrawal-address group or other unresolved validators under common control.
Distinct withdrawal-address groups remain separate, and holdings cannot be split.
These assignments are Merge groupings with additional moved mass at most $\rho_{00}$: retain the fixed group in each combination, or a largest validator holding when all members are unresolved.
If every unresolved validator is a separate controller distinct from all other groups, $z^W$ itself is the controller vector.

\paragraph{The conditional Merge certificates.}
Let $u=(u_1,\ldots,u_m)$ list the withdrawal-address group shares in decreasing order, and let $r$ list the unresolved validator shares.
Both use the full effective-balance denominator, so $\sum_i u_i=1-\rho_{00}$, $\sum_j r_j=\rho_{00}$, and $z^W=\sort(u,r)$.
Leaving every unresolved validator separate gives the smallest concentration ratios and HHI, and the largest threshold counts: merging can only increase concentration ratios and HHI.
At the other extreme, merge all unresolved validators into the largest fixed group, giving
$v^+=(u_1+\rho_{00},u_2,\ldots,u_m)$.
Any $k$ controllers hold at most $\CR_k(u)+\rho_{00}$, which $v^+$ attains for every $k$.
It therefore also maximizes HHI and minimizes threshold counts.
The sharp endpoints are
\[
\begin{aligned}
L_{\CR_k}&=\CR_k(z^W),& U_{\CR_k}&=\CR_k(v^+),\\
L_{\NC_\tau}&=\NC_\tau(v^+),& U_{\NC_\tau}&=\NC_\tau(z^W),\\
L_{\HHI}&=S_2(z^W),& U_{\HHI}&=S_2(v^+).
\end{aligned}
\]
Every endpoint is attained by one of these two groupings.
In particular, the HHI certificate is
\[
\left[S_2(u)+S_2(r),\ (u_1+\rho_{00})^2+\sum_{i=2}^m u_i^2\right].
\]
\Cref{tab:eth-merge-shift-summary} gives the numerical values.
For the separate Shift comparison at $\rho=0.10$, we allow partial reassignment from all groups and apply \cref{thm:shift-head,cor:shift-HHI}.

\section{Proofs for attribution with a complete observation}\label{app:static-proofs}

We first prove the Merge and Shift bounds, then the results for Gini and entropy.
The final subsection treats the additional alias-count assumption.

\subsection{Merge}

\begin{proof}[\cref{lem:merge-majorization}]
The $k$ largest labels lie in at most $k$ controller groups.
Those groups contain at least $\CR_k(x)$ mass, and the $k$ largest controller groups contain at least as much.
Thus $\CR_k(C_\Pi(x))\ge\CR_k(x)$ for every $k$.
The total mass is unchanged, which proves majorization.
\end{proof}

\begin{proof}[\cref{thm:merge-head}]
\Cref{lem:merge-majorization} gives $\CR_k(C_\Pi(x))\ge\CR_k(x)$ for every grouping $\Pi$.
It also gives $\NC_\tau(C_\Pi(x))\le\NC_\tau(x)$.
The unchanged grouping is feasible and attains both equalities.
The remaining bounds follow from the inclusion of Merge in Shift (\cref{lem:merge-shift-nesting}) and the Shift endpoints in \cref{thm:shift-head}.
\end{proof}

\begin{proof}[\cref{thm:merge-power,cor:merge-HHI}]
For a grouping $\Pi$, summing the change in each group's contribution gives
\begin{equation}\label{eq:merge-power-identity}
 S_p(C_\Pi(x))-S_p(x)
 =\sum_{B\in\Pi}\left(x(B)^p-\sum_{j\in B}x_j^p\right).
\end{equation}
Each term is nonnegative for $p>1$, so keeping all labels separate attains the lower endpoint $S_p(x)$.
To obtain the upper endpoint, consider any feasible partition.
In each group retain a largest holding $r_j$ and let $t_j$ be the sum of its other holdings, with the first group containing $x_1$.
Write $t=\sum_jt_j=R_x(\Pi)\le\rho$.
Instead transfer all those other holdings to $x_1$ and leave the retained holdings separate.
The new controller vector is $u=(x_1+t,r_2,\ldots,r_k)$ and uses the same mass $t$.
For every $\ell$, the original group totals satisfy
\[
 \CR_\ell(C_\Pi(x))\le \CR_\ell((r_j)_j)+t=\CR_\ell(u).
\]
Thus $u$ majorizes the original controller vector and has at least as large a power sum.
A maximizing partition can therefore have one merged group containing $x_1$; choosing its other labels gives the maximum over $D$ in \cref{eq:merge-sp-endpoints}.
Since $s_D\le a$, omitting the nonnegative donor contribution gives the conservative upper bound.
Setting $p=2$ proves \cref{cor:merge-HHI}.
The inclusion in Shift and the decreasing transformation $\Hill_2=1/\HHI$ give \cref{eq:merge-hill-budget}.
\end{proof}

\subsection{Shift}
LevelCap and TailTrim provide the least and most concentrated residuals, respectively.
The next two lemmas make this precise through their sorted prefix sums.

\begin{lemma}[Prefix-minimality of $\HD$]\label{lem:hd-prefix-min}
Let $x\in\R_+^m$ be sorted in decreasing order and $a\in[0,\sum_i x_i]$.
Among all nonnegative residuals $r\le x$ (coordinatewise) with $\sum_i(x_i-r_i)=a$, the residual $\HD(x,a)$ is majorization-minimal: for every $k=1,\dots,m$ and every such $r$,
\[
\sum_{i=1}^{k} r^{\downarrow}_i \;\ge\; \sum_{i=1}^{k}\HD(x,a)^{\downarrow}_i,
\]
where $z^{\downarrow}$ denotes the decreasing rearrangement of $z$.
In particular, $\HD(x,a)$ simultaneously minimizes every top-$k$ prefix sum (hence every $\CR_k$) and every Schur-convex symmetric functional of the residual.
\end{lemma}

\begin{proof}
Write $h_i=\min\{x_i,L\}$ for $h=\HD(x,a)$, and let $r\le x$ have the same total mass as $h$.
If $r\ne h$, choose a surplus coordinate $r_i>h_i$ and a deficit coordinate $r_j<h_j$.
The surplus forces $h_i=L$, since $h_i=x_i$ would contradict $r_i\le x_i$.
Thus $r_i>L$ and $r_j<h_j\le L$.
Transfer
\[
\varepsilon=\min\{r_i-L,\,h_j-r_j\}
\]
from coordinate $i$ to coordinate $j$.
The resulting residual $r'$ remains feasible and satisfies $r'_i\ge L\ge r'_j$.
This balancing two-coordinate exchange weakly decreases every sorted prefix sum, so $r\succ r'$ \cite[Ch.~1]{marshall2011majorization}.
At least one of the two coordinates now equals its value in $h$, and coordinates already equal to $h$ are never changed.
After finitely many exchanges the residual is $h$; transitivity gives $r\succ h$.
The prefix and Schur-convex inequalities follow from this ordering \cite[Chs.~1,3]{marshall2011majorization}.
\end{proof}

\begin{lemma}[Prefix-maximality of $\SD$]\label{lem:sd-prefix-max}
Let $y\in\R_+^m$ be sorted in decreasing order and $a\in[0,\sum_i y_i]$.
Among all nonnegative residuals $r\le y$ with $\sum_i(y_i-r_i)=a$, the residual $\SD(y,a)$ is majorization-maximal: for every $k=1,\dots,m$ and every such $r$,
\[
\sum_{i=1}^{k} \SD(y,a)^{\downarrow}_i \;\ge\; \sum_{i=1}^{k}r^{\downarrow}_i .
\]
Consequently $\SD(y,a)$ maximizes every top-$k$ prefix sum and every Schur-convex symmetric functional of the residual.
\end{lemma}

\begin{proof}
Write $s=\SD(y,a)$ and $R=\sum_i y_i-a$ for its remaining mass.
Because TailTrim removes the smallest coordinates first,
\[
\CR_k(s)=\min\{\CR_k(y),R\}.
\]
Every feasible residual $r\le y$ has total mass $R$ and satisfies
$\CR_k(r)\le\CR_k(y)$, so its prefixes obey the same upper bound.
Thus $s\succ r$, proving both claims.
\end{proof}

\begin{proof}[\cref{thm:shift-head}]
Fix a feasible allocation $w$ on a finite extension, retaining the label indices and padding $x$ with zeros.
For any set $A$ of at most $k$ labels,
\[
\sum_{i\in A}w_i\le\sum_{i\in A}x_i+d_{\TV}(w,x)
\le\CR_k(x)+\rho.
\]
Maximizing over $A$ and using total mass one gives the upper endpoint.
It is attained by moving $\min\{\rho,1-\CR_k(x)\}$ mass from outside the original top $k$ labels into that set.

For the lower endpoint, $r_i=\min\{x_i,w_i\}$ is a residual obtained by removing at most $\rho$ from $x$.
If necessary, remove more to obtain a residual $r'\le r$ of total mass $1-\rho$.
With $h=\HD(x,\rho)$, \cref{lem:hd-prefix-min} gives
$\CR_k(w)\ge\CR_k(r')\ge\CR_k(h)$.
Conversely, append $M$ new shares of size $\rho/M$ to $h$.
This is a feasible Shift allocation whose top-$k$ sum exceeds $\CR_k(h)$ by at most $k\rho/M$.
Letting $M$ grow proves the infimum; when $\rho=0$, the unchanged vector attains it.

The smallest threshold count is the first $k$ for which the attained upper prefix endpoint reaches $\tau$.
If $\tau\le1-\rho$, set $k_\star=\NC_\tau(h)$.
Every feasible allocation reaches $\tau$ by rank $k_\star$.
Choose an integer $M\ge1$ with
$M>(k_\star-1)\rho/(\tau-\CR_{k_\star-1}(h))$.
Then that preceding prefix remains below $\tau$, so the finite fragmentation above attains count $k_\star$.
Here $\CR_0=0$.
If $\rho>0$ and $\tau>1-\rho$, the residual mass is insufficient.
The fragmented allocation then needs at least
$\lceil M(\tau-(1-\rho))/\rho\rceil$ new shares to cross the threshold, which tends to infinity.
\end{proof}

\begin{proof}[\cref{thm:shift-power,cor:shift-HHI}]
For the upper endpoint, move $a$ from the smallest holdings to the largest.
The resulting vector $v=(x_1+a,\SD(y,a))$ is feasible and satisfies
\[
\CR_k(v)=\min\{1,\CR_k(x)+\rho\}\qquad(k\ge1).
\]
By \cref{thm:shift-head}, these prefixes dominate those of every feasible allocation $w$.
After zero-padding to equal length, $v\succ w$, so convexity gives $S_p(v)\ge S_p(w)$.
This is the most concentrated approximation of \cite[Lem.~1]{horodecki2018approximate}, with their $\ell_1$ radius equal to $2\rho$.

For the lower endpoint, use the residual $r'\le w$ of total mass $1-\rho$ constructed in the preceding proof.
By \cref{lem:hd-prefix-min},
\[
S_p(w)\ge S_p(r')\ge S_p(\HD(x,\rho)).
\]
Appending $M$ new shares of size $\rho/M$ to $\HD(x,\rho)$ gives the feasible value
\[
S_p(\HD(x,\rho))+\rho^pM^{1-p},
\]
which tends to this bound.
Finally, $S_p(\SD(y,a))\le S_p(y)$ gives the conservative upper bound.
Setting $p=2$ proves \cref{cor:shift-HHI}, including the term
$(x_1+a)^2-x_1^2=2ax_1+a^2$.
\end{proof}

\subsection{Gini and entropy under Shift}

\begin{proof}[\cref{prop:gini-shift}]
Write $x=(x_1,\ldots,x_n)$ with all $x_i>0$.
For $0<\delta<\min\{\rho,x_1\}$, reduce $x_1$ by $\delta$ and place $\delta/M$ on each of $M$ new labels.
The resulting vector $w^{(M)}$ has total variation distance $\delta$ from $x$.
For sufficiently large $M$, every original residual coordinate exceeds $\delta/M$.
The sum of differences between original and new coordinates is then
\[
M(1-\delta)-n\delta.
\]
Differences among original coordinates have a fixed nonnegative sum $D_\delta$, and differences among new coordinates vanish. Hence
\[
G(w^{(M)})=\frac{D_\delta+M(1-\delta)-n\delta}{n+M}
\longrightarrow1-\delta.
\]
Letting $\delta\downarrow0$ proves $U_G=1$, since the Gini coefficient of a finite list of positive holdings is less than one.
When $x=(1)$, the unchanged vector is feasible and has Gini zero, giving the interval hull $[0,1]$.
\end{proof}

\begin{proof}[\cref{prop:entropy-shift}]
Choose $j$ with $x_j>0$.
Set $\delta:=\min\{\rho,x_j/2\}>0$.
For each integer $M\ge1$, reduce coordinate $j$ by $\delta$ and distribute $\delta$ equally among $M$ new controller labels.
The resulting vector $w^{(M)}$ satisfies $d_{\TV}(w^{(M)},x)=\delta\le\rho$, while the new labels contribute
\[
-M\frac{\delta}{M}\log\frac{\delta}{M}
=\delta\log M-\delta\log\delta
\]
to entropy.
All other terms are independent of $M$, so $H(w^{(M)})\to+\infty$.
\end{proof}

\subsection{Alias-count extensions}

\begin{proof}[\cref{thm:Hill,thm:optimal-Hill}]
Let $x$ have $m$ positive labels and $w=C_\pi(x)$, where each group of $\pi$ contains at most $s$ labels.

\emph{Concentration ratios and threshold counts, (a)--(b).}
The $k$ largest labels lie in at most $k$ groups, while the $k$ largest groups contain at most $sk$ labels. Hence
\[
\CR_k(x)\le\CR_k(w)\le\CR_{sk}(x).
\]
Singleton groups attain the lower endpoint.
Grouping the largest $\min\{sk,m\}$ labels into at most $k$ groups, each of size at most $s$, attains the upper endpoint.
If $j=\NC_\tau(x)$, these inequalities give
$\lceil j/s\rceil\le\NC_\tau(w)\le j$.
Grouping the first $j$ labels into $\lceil j/s\rceil$ groups attains the lower count; singleton groups attain the upper count.

\emph{Power sums and entropy, (c)--(d).}
For $q>1$, convexity gives, for each group $B$,
\[
\sum_{i\in B}x_i^q\le x(B)^q
\le |B|^{q-1}\sum_{i\in B}x_i^q
\le s^{q-1}\sum_{i\in B}x_i^q.
\]
Summing over groups proves the power-sum bounds, with the lower endpoint attained by singleton groups.
For entropy, normalize the shares within each group as $p_i^B=x_i/x(B)$.
Then
\[
H(x)-H(w)=\sum_{B\in\pi}x(B)H(p^B)\in[0,\log s],
\]
because $p^B$ has at most $s$ positive entries.

\emph{Hill numbers, (e).}
For $q>0$, write $S_q(z)=\sum_i z_i^q$.
When $0<q<1$, concavity gives the reversed group inequalities and hence
$s^{q-1}S_q(x)\le S_q(w)\le S_q(x)$.
Applying $\Hill_q=S_q^{1/(1-q)}$ to these bounds and to part~(c) proves
$\Hill_q(x)/s\le\Hill_q(w)\le\Hill_q(x)$ for $q\ne1$.
For $q=1$, exponentiate the entropy bounds; for $q=\infty$, take reciprocals in $x_1\le w_1\le sx_1$.
For $q=0$, the number of groups ranges from $\lceil m/s\rceil$ to $m$, with both endpoints attainable.
Singleton groups attain the upper Hill endpoint for every $q$.
Finally, $ms$ equal labels grouped into $m$ groups of size $s$ have Hill numbers $ms$ and $m$, respectively, for every $q$.
This also proves the exact factor-$s$ sharpness in \cref{thm:optimal-Hill}.
\end{proof}

\begin{proof}[\cref{prop:alias-cap-capping}]
For each completion $z$, \cref{thm:Hill}(a) gives the attained attribution endpoints $\CR_k(z)$ and $\CR_{sk}(z)$.
Taking their infimum and supremum over completions yields
\[
L_{\CR_k}(O;s)=L_{\CR_k}(O;\IdAttr),
\qquad
U_{\CR_k}(O;s)=U_{\CR_{sk}}(O;\IdAttr).
\]
Substituting \cref{thm:capped-CR} at indices $k$ and $sk$ proves the formulas.
\end{proof}

\begin{proof}[\cref{prop:gini-s}]
Choose $0<\delta<1/s$ so that
$C=(s-1)(1-s\delta)/s\ge(s-1)/s-\varepsilon/2$.
Let $n$ be divisible by $s$ and large enough that $2Cs/n<\varepsilon$.
Construct $s$ types of $n$ labels each: type~1 has share $a/n$ per label, where $a=1-(s-1)\delta$, and each other type has share $\delta/n$ per label.
Their total mass is one.

For $m=0,s,2s,\ldots,n$, form $m$ groups containing one label of each type.
Within each type, group the remaining labels in sets of $s$.
The resulting vector $w^{(m)}$ has $n$ controllers:
\[
\begin{array}{c|ccc}
\text{share} & 1/n & sa/n & s\delta/n\\
\text{count} & m & (n-m)/s & (s-1)(n-m)/s.
\end{array}
\]
Only differences between these three share values contribute to Gini.
Summing them gives
\[
G(w^{(m)})
=\frac{(s-1)(1-s\delta)}{sn^2}
\bigl(2m(n-m)+(n-m)^2\bigr)
=C\left(1-\frac{m^2}{n^2}\right).
\]
These values run from $C$ to zero, with consecutive gaps at most $2Cs/n<\varepsilon$.
They therefore approximate every value in $[0,C]$, and hence in the claimed interval, within $\varepsilon$.
The two extreme partitions also give diameter at least $C\ge(s-1)/s-2\varepsilon$.
\end{proof}

\section{Proofs for capped observations}\label{app:capping-proofs}

\begin{proof}[\cref{thm:capped-CR}]
Write $P=\sum_{i=1}^N x_i$, $T=T_N$, and $c=x_N$.
Every completion has the observed first $N$ shares, proving~(a).
For $k>N$, only the largest $k-N$ omitted shares matter.

\emph{Unknown omitted count, (b).}
Their sum lies between zero and $\min\{T,(k-N)c\}$.
Dividing $T$ among $M$ equal omitted shares makes it tend to zero as $M\to\infty$; these completions respect the cap once $T/M\le c$.
For the upper endpoint, take as many omitted shares of size $c$ as possible, followed by the positive remainder, if any.
This completion has omitted top-$j$ sum $\min\{T,jc\}$ for every $j$, attaining the claimed upper bound.

\emph{Known omitted count, (c).}
Put $M=M_N$ and $j=\min\{k-N,M\}$.
The largest $j$ omitted shares have average at least $T/M$, so their sum is at least $jT/M$, attained by equal shares.
The same upper bound $\min\{T,jc\}$ holds.
Pad the packed tail from part~(b) with zeros to length $M$; feasibility ensures $T\le Mc$, so this is possible.
If it contains zeros, take $0<\lambda<1$ and combine a fraction $1-\lambda$ of this vector with a fraction $\lambda$ of the equal tail $(T/M,\ldots,T/M)$.
The result is positive, sorted, capped by $c$, and has total mass $T$.
As $\lambda\downarrow0$, its top-$j$ sum approaches the upper bound.
Thus that bound is a supremum even when strict positivity prevents attainment.
Adding $P$ proves both formulas.
\end{proof}

\begin{proof}[\cref{cor:cappedNC}]
If $P_N\ge\tau$, the observed holdings determine the crossing rank.
Otherwise write $\delta=\tau-P_N>0$ and $c=x_N$.
Since every omitted share is at most $c$, at least $j=\lceil\delta/c\rceil$ omitted labels are needed.
The packed completion in the proof of \cref{thm:capped-CR} attains this count.
In contrast, $M$ equal omitted shares require $\lceil M\delta/T_N\rceil$ labels, proving that the upper endpoint is unbounded when the omitted count is unknown.

With the count fixed at $M=M_N$, first suppose $\tau<1$, so $\delta<T_N$.
The largest $j$ omitted shares have supremum $\min\{T_N,jc\}\ge\delta$ by \cref{thm:capped-CR}(c).
If it exceeds $\delta$, some positive completion crosses the threshold by rank $N+j$.
If it equals $\delta$, then $jc=\delta<T_N\le Mc$, so $j<M$; take $j$ shares equal to $c$ and the others equal to $(T_N-jc)/(M-j)$.
They are positive and at most $c$, so the lower count is attained in this case too.
For $\tau=1$, all $M$ positive omitted shares are necessary.

Finally, the largest $r$ omitted shares always hold at least $rT_N/M$.
Thus $r=\lceil M\delta/T_N\rceil$ suffices for every completion, and equal omitted shares require exactly that many.
This proves the upper endpoint.
\end{proof}

\begin{proof}[\cref{thm:Spcap}]
The observed contribution $\sum_{i=1}^N x_i^p$ is fixed.
Dividing $T_N$ among $M$ equal omitted shares adds $T_N^pM^{1-p}$, which tends to zero; for sufficiently large $M$, these shares respect the cap $x_N$.
This proves the lower infimum.

The packed completion in the proof of \cref{thm:capped-CR} maximizes every sorted prefix over all completions.
It therefore majorizes every completion and, by convexity, maximizes $S_p$.
Its omitted contribution is $Q_Nx_N^p+R_N^p\le(Q_Nx_N+R_N)^p=T_N^p$.
This proves the upper endpoint and width bound, including HHI when $p=2$.
\end{proof}

\begin{proof}[\cref{prop:gini-cap,prop:entropy-cap}]
Fix $0<\varepsilon<1/2$ and observe one share $1-\varepsilon$, with omitted mass $\varepsilon$.
For every $M\ge1$, the completion
\[
z^{(M)}=(1-\varepsilon,\underbrace{\varepsilon/M,\ldots,\varepsilon/M}_{M\text{ shares}})
\]
is feasible.
Only the differences between the first share and the equal omitted shares contribute to Gini, giving
\[
G(z^{(M)})=\frac{M}{M+1}-\varepsilon.
\]
Its difference from $G(z^{(1)})$ tends to $1/2$, independently of $\varepsilon$.
Thus the Gini width need not vanish with omitted mass.
For entropy, the same completions satisfy
\[
H(z^{(M)})-H(z^{(1)})=\varepsilon\log M\longrightarrow+\infty,
\]
proving both the unbounded upper endpoint and the absence of uniform control by omitted mass.
\end{proof}

\begin{proof}[\cref{prop:gini-count}]
Write $M=M_N$, $T=T_N$, $c=x_N$, and let $y_1\ge\cdots\ge y_M>0$ be the omitted shares.
Splitting the pairwise differences into observed--observed, observed--omitted, and omitted--omitted pairs gives
\[
nG(z)=D_N+M(1-T)-NT+E(y),
\qquad
E(y)=\sum_{i<j}(y_i-y_j).
\]
Only $E(y)$ is unknown.
It is nonnegative and vanishes for the feasible equal tail $y_i=T/M$, proving the lower endpoint.

For the upper endpoint, rewrite it as
\[
E(y)=2\sum_{j=1}^{M-1}\CR_j(y)-(M-1)T
=\sum_{i=1}^M(M+1-2i)y_i.
\]
The first expression shows that maximizing every omitted prefix also maximizes $E$.
The packed tail from the proof of \cref{thm:capped-CR}(c) does so: $Q_N$ shares equal to $c$, then $R_N$ if positive, then zeros to length $M$.
The second expression gives its value
\[
E_N^{\max}=cQ_N(M-Q_N)+R_N(M-1-2Q_N).
\]
As in that proof, mixing this vector with an arbitrarily small fraction of the equal tail gives positive feasible tails approaching it.
Thus the upper bound is a supremum, attained if no zeros are needed.
Finally, the largest coefficient in $E(y)$ is $M-1$, so
\[
\diam\,\Iset_G(O_N^+(x);\IdAttr)
=\frac{E_N^{\max}}{n}\le\frac{(M-1)T}{n}\le T.
\]
\end{proof}

\section{Proofs for the composition and optimality results}
\label{app:composition-proofs}

\begin{lemma}[Attaining the Shift maximum by merging omitted holdings]\label{lem:merge-capped-attainment}
For the observation in \cref{thm:composition}, suppose $0\le\rho\le T_N$ and the omitted count is unknown.
Then $v^\star=(x_1+\rho,\SD(y^\star,\rho))$ is a Merge$(\rho)$ allocation for some completion.
\end{lemma}
\begin{proof}
For $\rho=0$, use the packed completion $z^\star$.
For $\rho>0$, choose an integer $K\ge\rho/x_N$.
Complete the observation with $K$ holdings of size $\rho/K$, and pack the remaining mass $T_N-\rho$ into holdings of size $x_N$ plus a positive remainder if needed.
Every omitted holding respects the cap. Merge the $K$ selected holdings into label 1, at moved-mass cost $\rho$.
The result consists of $x_1+\rho$, the other observed holdings, and the packed remainder $T_N-\rho$.
TailTrim removes omitted holdings first; trimming $\rho$ from a packed tail leaves the packed mass $T_N-\rho$.
Thus the result is $v^\star$, after discarding zeros and sorting.
\end{proof}

\begin{proof}[\cref{thm:composition}]
\emph{Merge.}
For every completion $z$ and feasible coarsening $w$,
$S_p(w)\ge S_p(z)\ge S_p(h)$ by \cref{thm:merge-power}.
Use singleton groups and divide the omitted mass among $M$ equal labels.
Their contribution $T_N^pM^{1-p}$ tends to zero, proving that the lower endpoint is sharp.
\Cref{lem:merge-shift-nesting} applies to each completion, so the Shift upper endpoint below also bounds Merge.

\emph{Shift: lower endpoint.}
Put $a_h=\min\{\rho,P_N\}$ and $r=\HD(h,a_h)$.
Any feasible Shift removes at most $a_h$ from the observed holdings.
Its residual there can be reduced further, if necessary, to have total mass $P_N-a_h$.
By \cref{lem:hd-prefix-min}, that residual contributes at least $S_p(r)$; every other contribution is nonnegative.
Hence $S_p(w)\ge S_p(r)$ for every completion and feasible attribution.

To approach the bound, choose $M$ omitted shares of size $T_N/M$, reduce $h$ to $r$, and assign the removed mass to $M$ new controllers of size $a_h/M$.
For sufficiently large $M$, the omitted shares respect the cap $x_N$.
The reassigned mass is $a_h\le \rho$, and the resulting value is
\[
S_p(r)+(T_N^p+a_h^p)M^{1-p}\longrightarrow S_p(r).
\]
Zero new shares are discarded when $a_h=0$.

\emph{Shift: upper endpoint.}
The packed completion $z^\star$ maximizes every sorted prefix among completions by \cref{thm:capped-CR}.
Moving $a$ from its smallest holdings to its largest gives the feasible allocation
$v^\star=(x_1+a,\SD(y^\star,a))$.
For every completion $z$ and feasible output $w$, \cref{thm:shift-head} gives
\[
\CR_k(w)\le\min\{1,\CR_k(z)+\rho\}
\le\min\{1,\CR_k(z^\star)+\rho\}=\CR_k(v^\star).
\]
Thus $v^\star$ majorizes every such $w$ and maximizes $S_p$, proving the attained upper endpoint.
The inequality $S_p(\SD(y^\star,a))\le S_p(y^\star)$ gives the conservative upper bound; setting $p=2$ gives HHI.
When $\rho\le T_N$, \cref{lem:merge-capped-attainment} attains this upper endpoint under Merge as well.
\end{proof}

\begin{proof}[\cref{thm:joint-head}]
For each completion, Merge cannot decrease $\CR_k$ or increase $\NC_\tau$ by \cref{thm:merge-head}.
The unchanged grouping is feasible, so taking the infimum or supremum over completions gives the two Merge equalities.
The inclusion in Shift gives the stated conservative upper bound for Merge.
When $\rho\le T_N$, the allocation in \cref{lem:merge-capped-attainment} simultaneously maximizes every $\CR_k$ and hence minimizes every $\NC_\tau$, proving equality in the two remaining Merge bounds.

For Shift, \cref{thm:shift-head} bounds $\CR_k$ above by $\min\{1,\CR_k(z)+\rho\}$ on each completion $z$.
The packed completion from \cref{thm:capped-CR} maximizes $\CR_k(z)$, and a Shift transfer attains the displayed upper endpoint.
To prove the lower endpoint, let $d$ be the mass removed from the observed coordinates by a feasible Shift assignment.
Then $d\le\min\{\rho,P_N\}$, and the final vector contains a residual $r\le h$ obtained by removing $d$ from $h$.
By the prefix-minimality of LevelCap (\cref{lem:hd-prefix-min}),
\[
\CR_k(w)\ge\CR_k(r)\ge\CR_k(\HD(h,d))
\ge\CR_k\bigl(\HD(h,\min\{\rho,P_N\})\bigr).
\]
For the reverse inequality, drain $\min\{\rho,P_N\}$ from $h$ by LevelCap and divide both the omitted mass and the drained mass among increasingly many small holdings and new controllers, respectively.
Their contributions to the largest $k$ shares tend to zero.
The threshold-count formula follows because $\NC_\tau(w)$ is the first rank $k$ for which $\CR_k(w)\ge\tau$; the upper $\CR_k$ endpoint above is attained for each $k$.
If $\tau\le P_N-\min\{\rho,P_N\}$, the lower $\CR_k$ bound gives $\NC_\tau(w)\le\NC_\tau(\HD(h,\min\{\rho,P_N\}))$ for every feasible $w$.
The fragmentation construction attains this count for sufficiently many small holdings.
If $\tau>P_N-\min\{\rho,P_N\}$, the same construction makes the threshold count arbitrarily large.
\end{proof}

\begin{proof}[\cref{thm:joint-gini-entropy}]
For the unknown-count claims, choose $0<\delta<T_N$, place $T_N-\delta$ into finitely many omitted holdings no larger than $x_N$, and divide $\delta$ among $M$ further holdings.
As $M\to\infty$, their Gini coefficient tends to $1-\delta$; letting $\delta\downarrow0$ gives upper endpoint one.
For fixed $\delta>0$, their entropy includes a term $\delta\log M$ and is unbounded.
Leaving the labels separate is feasible under both models.

The proof of \cref{thm:composition} shows that $v^\star$ majorizes every jointly feasible Shift allocation.
Entropy is Schur-concave and unchanged by zero-padding, so $H(v^\star)$ is its attained minimum.
\Cref{lem:merge-capped-attainment} proves the Merge equality for $\rho\le T_N$.

With a known omitted count, every completion has $n=N+M_N$ positive holdings, and Merge has at most $n$ controllers.
For any probability vector with $m\le n$ positive shares, the Gini definition gives $G\le1-1/m\le1-1/n$, while entropy is at most $\log m\le\log n$.
Finally, any one feasible completion and \cref{prop:gini-shift,prop:entropy-shift} give the stated Shift endpoints when $\rho>0$.
\end{proof}

\begin{proof}[\cref{thm:optimal-Sp}]
\emph{Capping, (a).}
For $x=(1-\varepsilon,\varepsilon)$ and $N=1$, the omitted share $\varepsilon\le1-\varepsilon$ fits below the observed cap.
By \cref{thm:Spcap}, the lower endpoint is $(1-\varepsilon)^p$ and the upper endpoint is $(1-\varepsilon)^p+\varepsilon^p$.
Their difference is exactly $\varepsilon^p$.

\emph{Merge, (b).}
For a donor set of total share $s\le\rho$, \cref{thm:merge-power} bounds the increase by $(x_1+s)^p-x_1^p$.
Since $x_1\le1-s$ and this expression increases with $x_1$, it is at most
$1-(1-s)^p\le B_p(\rho)$.
For $0<\rho<1$, take $x=(1-\rho,\rho/K,\ldots,\rho/K)$ with $K$ large enough that $1-\rho$ is a largest holding.
Merge all holdings into it at cost $\rho$.
The increase is
\[
 1-(1-\rho)^p-\rho^pK^{1-p}\longrightarrow B_p(\rho).
\]
For $\rho=1$, merging $K$ equal holdings costs $1-1/K$ and gives an increase $1-K^{1-p}\to1$; for $\rho=0$, the width is zero.
Finally, $B_p(\rho)/\rho\to p$ as $\rho\downarrow0$, ruling out a universal $o(\rho)$ width.

\emph{Joint uncertainty, (c).}
Fix $0<\rho<1$ and take $0<\varepsilon\le\min\{\rho/3,(1-\rho)/2\}$.
Write $K=\lfloor(\rho-\varepsilon)/\varepsilon\rfloor\ge2$ and $R=\rho-\varepsilon-K\varepsilon\in[0,\varepsilon)$.
Observe the $N=K+1$ shares
\[
 h=\bigl(1-\rho,\,\varepsilon+R,\,
 \underbrace{\varepsilon,\ldots,\varepsilon}_{K-1\text{ shares}}\bigr).
\]
They sum to $1-\varepsilon$, and the smallest is $\varepsilon$, so one omitted holding of size $\varepsilon$ is feasible.
Merging the entire completion into the largest holding costs $\rho$ and gives $S_p=1$.
The lower endpoint is $S_p(h)$ by \cref{thm:composition}.
The observed holdings other than $1-\rho$ have total mass $\rho-\varepsilon$ and size at most $2\varepsilon$, so
\[
 \diam\,\Iset_{S_p}(O;\Merge(\rho))
 \ge B_p(\rho)-(\rho-\varepsilon)(2\varepsilon)^{p-1}.
\]
The last term tends to zero with $\varepsilon$.
Conversely, (b) and the capping bound give width at most $\varepsilon^p+B_p(\rho)$ for every observation with omitted mass $\varepsilon$.
These bounds prove the stated fixed-$\rho$ limit.
\end{proof}

\clearpage
\section{Combining certificates across dates}\label{app:temporal}

Suppose we want to bound the minimum, maximum or mean of a metric over several dates.
These summaries are continuous and cannot decrease when we increase any one of the values.
If the endpoints are finite and we can choose allocations independently across dates, applying the summary to all lower endpoints gives the lower bound. Applying it to all upper endpoints gives the upper bound.

\begin{theorem}[Combining certificates across dates]\label{thm:temporal}
Let $I=\{t_1,\dots,t_T\}$ be a finite time window, let
\[
\begin{aligned}
 \Fset_\Theta(O_{t_\ell})
 &:=\{(x,w):x\in\Xset(O_{t_\ell}),\ w\in\W_\Theta(x)\},\\
 \Hpath_\Theta(O_I)
 &:=\prod_{\ell=1}^T \Fset_\Theta(O_{t_\ell}).
\end{aligned}
\]
Let $A:\R^T\to\R$ be continuous and coordinatewise nondecreasing.
For a metric $M$ whose per-date endpoints are finite, define the path summary
\[
A_M(w_\bullet):=A\bigl(M(w_{t_1}),\dots,M(w_{t_T})\bigr).
\]
Let $L_{M,A}(O_I;\Theta)$ and $U_{M,A}(O_I;\Theta)$ be its infimum and supremum over paths in $\Hpath_\Theta(O_I)$.
Then
\[
 L_{M,A}(O_I;\Theta)=A\bigl(L_M(O_{t_1};\Theta),\dots,L_M(O_{t_T};\Theta)\bigr),
\]
and
\[
 U_{M,A}(O_I;\Theta)=A\bigl(U_M(O_{t_1};\Theta),\dots,U_M(O_{t_T};\Theta)\bigr).
\]
\end{theorem}

\begin{proof}[\cref{thm:temporal}]
Write $l_\ell$ and $u_\ell$ for the per-date lower and upper endpoints.
Monotonicity bounds every feasible summary between $A(l_1,\ldots,l_T)$ and $A(u_1,\ldots,u_T)$.
For each $\varepsilon>0$, choose a feasible value within $\varepsilon$ of each lower endpoint.
Because no assumption links allocations at different dates, these choices are jointly feasible, and continuity of $A$ makes their summaries converge to $A(l_1,\ldots,l_T)$.
Choosing values near the upper endpoints proves the other equality in the same way.
\end{proof}

\end{document}